\documentclass[aps,prd,nofootinbib,superscriptaddress]{revtex4}

\usepackage{graphicx}
\usepackage{natbib}
\usepackage{amsmath}  
\usepackage{amsfonts}
\usepackage{amssymb}
\usepackage{natbib} 
\usepackage{graphicx} 
\usepackage{xspace}
\usepackage{color}
\usepackage{url}
\usepackage{braket}

\usepackage{ulem}
\usepackage{color}
\def\bm{\boldmath}

\begin{document}

\title{
Nuclear bound states of two-flavored heavy-heavy mesons, {\bm $B_c, B_s$, and $D_s$} }

\author{G.~N.~Zeminiani}
\email{guilherme.zeminiani@gmail.com}
\affiliation{Programa de P\'{o}sgradua\c{c}\~{a}o em Astrof\'{i}sica e F\'{i}sica Computacional,
Universidade Cidade de S\~ao Paulo (UNICID), 
01506-000, S\~ao Paulo, SP, Brazil}

\author{K.~Tsushima}
\email{kazuo.tsushima@gmail.com,  kazuo.tsushima@cruzeirodosul.edu.br}
\affiliation{Programa de P\'{o}sgradua\c{c}\~{a}o em Astrof\'{i}sica e F\'{i}sica Computacional,
Universidade Cidade de S\~ao Paulo (UNICID),
01506-000, S\~ao Paulo, SP, Brazil}





\begin{abstract}
For the first time, we study the possible formation of
nuclear bound states of ``two-flavored heavy-heavy mesons'' with a strange quark,
$B_s$, and $D_s$ with various nuclei,
$^{4}$He, $^{12}$C, $^{16}$O, $^{40}$Ca, $^{48}$Ca, $^{90}$Zr, and $^{208}$Pb.
For the heavy-heavy meson $B_c$, extended results are presented,
including those previously studied for $B_c-^{12}$C~\cite{Zeminiani:2024dyo}.
We numerically solve the Klein-Gordon equation in momentum space
and obtain the bound-state energies and the corresponding
coordinate-space wave functions for each energy level of the meson-nucleus systems.
The attractive strong potentials for the
$B_c$, $B_s$ and $D_s$ mesons in nuclei are calculated from their mass shifts
in symmetric nuclear matter and then in nuclei in the local density approximation.
The negative mass shifts of the mesons containing any light quark flavors
($u$ and $d$) may be attributed to a signature of
partial restoration of chiral symmetry, but only in an empirical sense within
the present approach, because the free-space masses of hadrons and valence quarks
are the inputs, and they are not based on quark condensates
or spontaneous or dynamical chiral symmetry breaking mechanisms.
In this study, our focus is on the non-light-flavored mesons $B_c, B_s$, and $D_s$.
Thus, by studying their nuclear bound states, we probe the effects of partial
restoration of chiral symmetry arising from the surrounding nuclear
medium, which results in modifying the properties of these mesons.
This point can be a new aspect compared to those existing studies 
on the effects of partial restoration of chiral symmetry for hadrons containing
at least one light quark flavor.
In practice, the mass shifts of non-light-flavored heavy-heavy mesons in this study
originate from the interactions of the intermediate
state excited light-flavored mesons, which directly interact with the surrounding nuclear
medium and modify their properties in medium.
\end{abstract}

\maketitle

\section{Introduction}

Hadrons under extreme conditions, such as under dense nuclear environments,
are expected to have their properties modified as a consequence of
partial restoration of chiral symmetry~\cite{Krein:2010vp,Tsushima:2011kh,Ko:1992tp,Asakawa:1992ht}.
In the light quark sector $u$ and $d$ (we treat $s$-quark as ``heavy'' in this study)
such a behavior is naturally expected, since
the light quark condensate $\langle \bar{q}q \rangle$
(the order parameter of chiral symmetry), appreciably diminishes as the nuclear density
increases~\cite{Hatsuda:1994pi,Hayano:2008vn}, and the reduction has
recently been confirmed via the deeply bound pionic atoms~\cite{piAF:2022gvw}.
As the nuclear/baryon density increases with zero temperature,
the effective masses of hadrons are expected to decrease.
This downward shift of effective mass can be regarded as an attractive
Lorentz scalar potential.
When a meson is produced inside an atomic nucleus, this attractive potential can be strong enough
to form a meson-nucleus bound state. Experimental observations of such bound states
(provided that the width of the bound states are small enough to observe)
indicate that the negative mass shift
may serve as evidence of partial restoration of chiral symmetry restoration.
The study of hadronic interactions with the nuclear medium is therefore one of
the most important tools for understanding the properties of strongly interacting matter
and restoration of chiral symmetry.

Theoretical predictions of deeply bound light-meson-atomic atomic states
were made in the mid 1980's~\cite{Friedman:1984yg},
which were later confirmed in 1996 by a pionic atom that was observed
through $^{208}$Pb($d$, $^3$He) reaction~\cite{Yamazaki:1996ch},
and soon led to various subsequent studies proposing other possible
meson–nucleus bound states~\cite{Hayano:1998sy,Tsushima:1998qw,Tsushima:1998ru}.
In the case of the $\eta$ meson,
it was first conceived as being bound to the nucleus solely by the strong interaction
by Haider and Liu~\cite{Haider:1986sa}, and the $\eta$ and $\eta'$ 
mesons have since been regarded as promising candidates for
such meson-nucleus bound
systems~\cite{Metag:2017yuh,Bass:2018xmz,Khreptak:2023lbh,Cobos-Martinez:2023hbp},
with the distinction of $\eta'$, for the reduction of its mass in a nuclear medium is 
also related to the U(1)$_A$ 
anomaly~\cite{Nagahiro:2004qz,Jido:2011pq}.
A recent semi-exclusive measurement of a $^{12}$C($p$, $d$) reaction have
indicated a possible formation of $\eta'$-mesic nuclei for a real potential depth of about
$-61$ MeV, with a local statistical significance of 3.5$\sigma$~\cite{e-PRiME:2025fer},
which is compatible with photoproduction experiments that have constrained the real part of the
$\eta'$-nucleus potential to be about $-40$ MeV at normal nuclear density~\cite{CBELSATAPS:2013waf}.
Further recent experimental studies by LEPS2/BGOegg Collaboration~\cite{LEPS2BGOegg:2026xxj}
extracted the $\eta'(958)$ mass shift in a nuclear medium of $-57.5^{+5.7}_{-27.8}$ MeV
at the normal nuclear density with
a significance above 3.7 $\sigma$, where the consistent mass shift of about $-60$ MeV was predicted
by the quark-meson coupling (QMC) model~\cite{Tsushima:1998qp,Cobos-Martinez:2023hbp}.
For the $\phi$ meson, an analysis of the $p$-$\phi$
correlation function indicates a possible $p$-$\phi$ bound state~\cite{Chizzali:2022pjd},
and a $\phi$-$NN$ bound state is predicted by the Faddeev three-body approach using 
the $\phi$-$N$ potential extracted from the lattice QCD simulations~\cite{Etminan:2024vkv}.
Note that, in the ideal-mixing (many experimental evidence supports) $\phi$-meson
is a closed- or hidden-strange meson which does not contain light flavors.
The $\phi$-nucleus bound states are also predicted based on the $\phi$ mass shift
calculated in the QMC model~\cite{Cobos-Martinez:2017vtr,Cobos-Martinez:2017woo}.
(The mass shift of $\phi$ in a more realistic situation with the finite momentum
in nuclear matter was studied in Refs.~\cite{Kim:2019ybi,Arifi:2026eus}.)

In the case of hadrons containing heavy quarks similar to (ideally-mixed) $\phi$,
their treatment in nuclear medium should be different,
since they do not contain any light-flavor quarks, the direct effects
due to the reduction in the light-quark condensates cannot naively be applicable.
The masses of the charm and bottom quarks are not expected to directly/strongly be
affected by partial restoration of chiral symmetry, where their free-space masses
mainly come from the Higgs mechanism. Based on this, in the QMC model
that we rely on, they do not
couple directly to the scalar and vector mean fields
in the nuclear medium~\cite{Tsushima:2002cc}.
Namely, they do not directly interact with the nuclear medium.
Still, the heavy-light $D$ and $B$ mesons can directly interact
with the nuclear medium generally,
and their in-medium properties have been studied using various
approaches~\cite{Tsushima:1998ru,Hilger:2008jg,Tolos:2007vh,Suzuki:2015est,Hosaka:2016ypm,
Krein:2017usp}, with predictions that differ even in the sign of the mass shift.
For heavy quarkonia, charmonium-nucleus
systems were proposed in 1989~\cite{Brodsky:1989jd}, followed by many
studies~\cite{Krein:2010vp,Tsushima:2011kh,Hosaka:2016ypm,Metag:2017yuh,Krein:2017usp,Lee:2000csl,
Krein:2013rha,Klingl:1998sr,Hayashigaki:1998ey,Kumar:2010hs,Belyaev:2006vn,Yokota:2013sfa,
Peskin:1979va,Kharzeev:1995ij,Kaidalov:1992hd,Luke:1992tm,deTeramond:1997ny,Brodsky:1997gh,
Sibirtsev:2005ex,Voloshin:2007dx,TarrusCastella:2018php,Cobos-Martinez:2020ynh}
and lattice QCD calculations~\cite{Yokokawa:2006td,Kawanai:2010ev,Skerbis:2018lew} on these states.
The Okubo-Zweig-Iizuka rule dictates the suppression of the light hadron exchange in the
heavy quarkonium-nucleus interaction, and then the interaction must occur primarily by
multigluon exchange, namely, a QCD van der Waals type of interaction~\cite{Brodsky:1997gh}.
Looking at different possibilities, an alternative (effective) mechanism for the
quarkonium-nucleus interaction is considered, in which the quarkonium mass (Lorentz scalar)
modification is estimated by the enhanced in-medium self-energies via the excitations
of intermediate-state hadrons with light quarks~\cite{Cobos-Martinez:2020ynh}.
Using this approach, we have studied further the bottomonium-nucleus systems and predicted
that the $\Upsilon$ and $\eta_b$ mesons can form strong nuclear bound states with various
nuclei~\cite{Zeminiani:2020aho,Zeminiani:2021vaq,Zeminiani:2021xvw,Cobos-Martinez:2022fmt},
provided that they are produced inside a nucleus with very low relative momenta to the nucleus.
The heavy-light $B$, $D$ and $K$ meson-$^{12}$C bound states have also been studied
recently~\cite{Zeminiani:2025dpr}, and a review of the heavy-heavy and heavy-light mesons
in cold nuclear matter is given in Ref.~\cite{Cobos-Martinez:2025iqg}.

Differently from the heavy quarkonia, two-flavored heavy-heavy mesons,
$B_c$, $B_s$ and $D_s$, cannot annihilate through the strong interaction,
and are expected to decay only weakly.
More importantly for their nuclear bound states, they have
no significant open two-body strong absorption channel on a nucleon.
Their nuclear bound states are therefore expected to have narrow widths,
and the narrow widths are crucial for the experimental observation.

Since the observation of the $B_c$ meson~\cite{CDF:1998ihx}, the production of the two-flavored
heavy-heavy mesons in heavy ion collisions and their interactions
with the nuclear medium have become relevant topics.
In elementary collisions the $B_c$ meson is rarely produced, because its formation
requires the simultaneous production of a $b\bar{b}$ and a $c\bar{c}$ pair, and the
recombination of a $b$ ($\bar{b}$) and a $c$ ($\bar{c}$)
quark from the same hard process into a quark-antiquark pair.
In the quark-gluon plasma, on the other hand, a $b$ (or $\bar{b}$)
can recombine with
$c$ (or $\bar{c}$) present in the medium, and
the $B_c$ (or ``anti-$B_c$'') production was predicted
to be strongly enhanced, which makes the $B_c$ meson a unique signature of
deconfinement~\cite{Schroedter:2000ek,Wu:2023djn}.
The $B_c$ meson has indeed been observed in Pb-Pb collisions at the LHC by the CMS
Collaboration~\cite{CMS:2022sxl}.
Similarly, the $D_s$ and $B_s$ mesons are sensitive to the strangeness
enhancement in the quark-gluon plasma, and they have been measured in Pb-Pb collisions
by the ALICE and CMS Collaborations~\cite{ALICE:2021kfc,CMS:2021mzx}.
After hadronization, these mesons traverse the hadronic matter
before they are detected, and their interactions with the surrounding
nucleons may modify their final yields.
A quantitative interpretation of the measured yields as signatures of the quark-gluon plasma,
therefore, requires the knowledge of the interactions of these mesons with nucleons and
nuclear matter.

In our previous works, we estimated the in-medium mass shifts of the $B_c$, $B^*_c$,
$B_s$, $B^*_s$, $D_s$ and $D^*_s$ mesons in symmetric nuclear
matter~\cite{Zeminiani:2023gqc,Tsushima:2025zlj},
from the self-energies with the intermediate-state excitations of
heavy-light mesons, whose in-medium masses are calculated by the QMC
model~\cite{Guichon:1987jp,Guichon:1995ue,Tsushima:2002cc,Tsushima:1997df,Saito:1996sf,Saito:2005rv,
Tsushima:2019wmq},
and studied initially the $B_c^\pm$-$^{12}$C bound states~\cite{Zeminiani:2024dyo}.
In the present article, we extend this study to the $B_c$-, $B_s$- and $D_s$-nucleus systems
(in a cold nuclear medium) for various nuclei, $^4$He, $^{12}$C, $^{16}$O, $^{40}$Ca,
$^{48}$Ca, $^{90}$Zr and $^{208}$Pb.
Note that, it is for the first time that the $B_s$- and $D_s$-nucleus bound states
are studied.
To obtain the bound-state energies and the corresponding coordinate-space wave functions,
we solve the Klein-Gordon equation in momentum
space~\cite{Kwan:1978zh,Kwon:1978tz,Heddle:1985dh,Zeminiani:2024dyo},
including the Coulomb potentials for the charged $B_c^\pm$ and $D_s^\pm$ mesons,
which are calculated self-consistently in the QMC model when the mesons are absent.
(One can safely ignore the effects of the self-consistent Coulomb interactions
of the charged mesons on the nuclear Coulomb field, although the Klein-Gordon equation
for the charged mesons must contain the nuclear Coulomb field/potential.) 

This article is organized as follows. In Sec.~\ref{scmss} we discuss the downward
mass shifts of the $B_c$, $B_s$ and $D_s$ mesons in symmetric nuclear matter.
In Sec.~\ref{scbst} we relate the mass shift with the attractive meson-nucleus
potential, and discuss the method used to solve the Klein-Gordon equation in momentum space.
The results for the bound-state energies and wave functions are presented in Sec.~\ref{scrslt},
and the summary and conclusions are given in Sec.~\ref{sccncl}.
The detailed tables of the nuclear bound-state energies
for the $B_c, B_s$ and $D_s$ mesons are given in Appendix~\ref{ApxA}.

\begin{figure}[!htb]%
\centering
\includegraphics[scale=0.5]{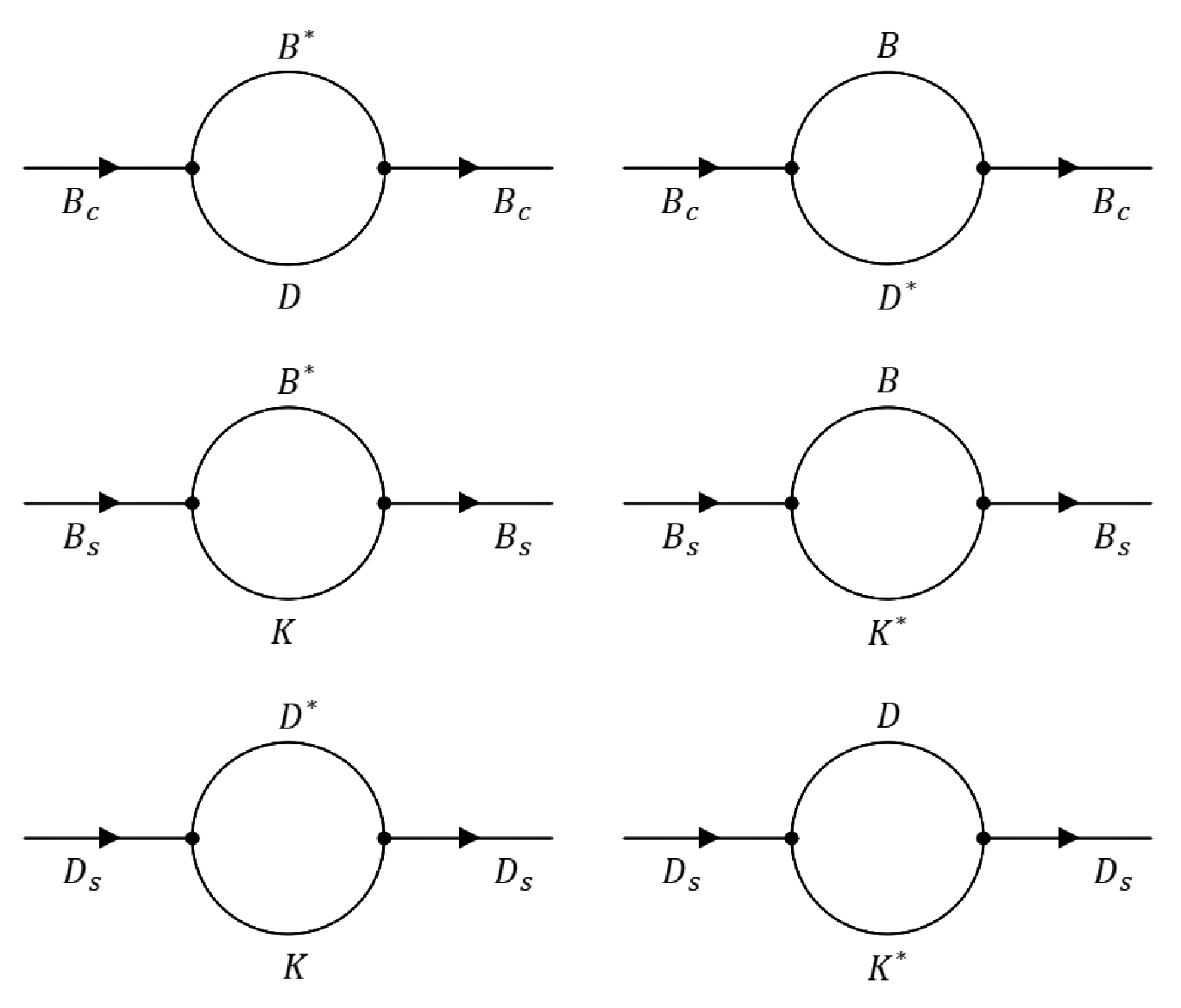}
\caption{Diagrammatic representation of the lowest order one-loop contributions
to the $B_c$ (top), $B_s$ (middle) and $D_s$ (bottom) self-energies.}
\label{selfen}
\end{figure}

\section{Meson mass shifts in nuclear matter}
\label{scmss}

The lowest order one-loop contributions to the self-energies of the $B_c$, $B_s$ and $D_s$ mesons
are represented in Fig.~\ref{selfen}. Because the  intermediate state mesons contain light quarks,
the nuclear medium modifies their energies and masses, changing their contribution to the
self-energies in medium, resulting in the in-medium mass shifts of
the heavy mesons.
The self-energies are calculated based on the following SU(5) effective Lagrangian densities

\begin{eqnarray}
    \mathcal{L}_{B_{c}B^{*}D} &=& ig_{B_{c}B^{*}D}
    [(\partial_{\mu}B^{-}_{c}){D}
    - B^{-}_{c}(\partial_{\mu}{D})] B^{* \mu} + H.c., \nonumber 
		\\
    \mathcal{L}_{B_{c}BD^{*}} &=& ig_{B_{c}BD^{*}}
    [(\partial_{\mu}B^{+}_{c})\overline{B}
    - B_c^{+}(\partial_{\mu}\overline{B})] \overline{D^{*}}^\mu + H.c., \nonumber 
		\\
		\mathcal{L}_{B_sB^{*}K} &=& ig_{B_sB^{*}K}[(\partial_{\mu}\overline{B^0_s})\overline{K}
     - \overline{B^0_s} (\partial_{\mu}\overline{K})]{B}^{* \mu} + H.c., \nonumber 
		\\
     \mathcal{L}_{B_sBK^*} &=& ig_{B_sBK^*}[(\partial_{\mu}{B^0_s})\overline{B}
     - {B^0_s}(\partial_{\mu}\overline{B})]{K}^{* \mu} + H.c., \nonumber 
		\\
     \mathcal{L}_{D_sD^{*}K} &=& ig_{D_sD^{*}K}[(\partial_{\mu}D_{s}^+)\overline{K}
    - D_s^+ (\partial_\mu \overline{K})]\overline{D^*}^\mu + H.c., \nonumber 
		\\
    \mathcal{L}_{D_sDK^*} &=& ig_{D_sDK^*}[(\partial_{\mu}D^-_{s})D
    - D_{s}^- (\partial_{\mu}D)  ]{K}^{* {\mu}} + H.c., 
\end{eqnarray}
where the following conventions are used:
\begin{align*}
B&=\begin{pmatrix}
        B^{+}\\
        B^{0}
       \end{pmatrix}, & \overline{B}=\begin{pmatrix}
       B^{-} & \overline{B^{0}} \end{pmatrix},
			& &B^{*} =\begin{pmatrix}
        B^{*+}\\
        B^{*0}
       \end{pmatrix}, & &\overline{B^{*}}&=\begin{pmatrix}
       B^{*-} & \overline{B^{*0}} \end{pmatrix},\\
\end{align*}
\begin{align*}
\overline{D}&=\begin{pmatrix}
        \overline{D^{0}}\\
        D^{-}
       \end{pmatrix}, & D=\begin{pmatrix}
       D^{0} & D^{+} \end{pmatrix},  
			& &\overline{D^{*}} =\begin{pmatrix}
        \overline{D^{*0}}\\
        D^{*-}
       \end{pmatrix}, & &D^{*}&=\begin{pmatrix}
       D^{*0} & D^{*+} \end{pmatrix},\\         
\end{align*}
\begin{align*}
K&=\begin{pmatrix}
        K^{+}\\
        K^{0}
       \end{pmatrix}, & \overline{K}=\begin{pmatrix}
       K^{-} & \overline{K^{0}} \end{pmatrix},
			& &K^{*} =\begin{pmatrix}
        K^{*+}\\
        K^{*0}
       \end{pmatrix}, & &\overline{K^{*}}&=\begin{pmatrix}
       K^{*-} & \overline{K^{*0}} \end{pmatrix}.\\
\end{align*}
The coupling constants for each vertex are obtained from the universal SU(5) coupling $g$, which is
fixed by the $\Upsilon$ decay data $\Gamma(\Upsilon \to e^+ e^-)$
using the vector meson dominance (VMD) model~\cite{Zeminiani:2020aho}
\begin{equation}
g_{B_{c} DB^*} = g_{B_{c} BD^*} =
g_{B_{s} KB^*} = g_{B_{s} BK^*} = 
g_{D_{s} KD^*} = g_{D_{s} DK^*} = 
\frac{g}{2\sqrt{2}} \approx 11.9.
\end{equation}

The mass shift in nuclear medium of a meson $h$ (= $B_{c}$, $B_{s}$, $D_{s}$) is given by
\begin{equation}
\label{mshift}
\Delta m_{h} = m^*_{h} - m_{h},
\end{equation}
with the free-space physical mass being self-consistently reproduced by
\begin{equation}
m^{2}_{h} = \left(m^{0}_{h}\right)^{2} - 
|\Sigma_{h} (k^{2}=m^{2}_{h})|,
\label{phymass}
\end{equation}
where $\Sigma_{h}$ is the total self-energy and $m^{0}_{h}$ is the bare mass, which is fixed in
free space. The in-medium mass $m_{h}^{*}$ is calculated likewise, using the in-medium masses of the
$B$, $B^*$, $D$, $D^*$, $K$ and $K^*$ mesons, that are calculated using the
QMC model~\cite{Guichon:1987jp,Guichon:1995ue,Saito:1996sf}, where the vector potentials of the intermediate state meson pairs are cancelled out
and they have no contributions to the self-energies (quark-based baryon number conservation).

Neglecting any possible effects of the in-medium (strong-interaction-originated) widths,
as an example,
the $B^*D$ loop contribution to the $B_c$ self-energy in nuclear medium is given by
\begin{equation}
    \Sigma^{B^{*}D}_{B_{c}}(m^*_{B_{c}}) = \frac {-4g^{2}_{B_{c}B^{*}D}}{\pi^{2}} \int d|\textbf{k}| 
    |\textbf{k}|^{2} I_{B_c}^{B^{*}D}(|\textbf{k}|)
    F_{B_c B^* D} (\textbf{k}^2),
\label{SigBsD}
\end{equation}
where $I_{B_c}^{B^{*}D} (|\textbf{k}|)$ is expressed,
after the Cauchy integral with respect to $k^0$ complex plane shifting $k^0$ variable for the
vector potential as,
\begin{eqnarray}
    I_{B_c}^{B^{*}D} (|\textbf{k}|) &=& 
    \left. \frac{m^{*2}_{B_c} \left(-1 + k^2_0 / m^{*2}_{B^*} \right)}
    {(k_0 - \omega^*_{B^*}) (k_0 - m^{*}_{B_c} + \omega^*_D)
    (k_0 - m^{*}_{B_c} -\omega^*_D)}
    \right|_{k_{0} = -\omega^*_{B^*} }
    \nonumber \\
    && \left. \hspace{5ex} + \frac{m^{*2}_{B_c} \left( -1 + k^2_0 / m^{*2}_{B^*} \right) }
    {(k_0 + \omega^*_{B^*}) (k_0 - \omega^*_{B^*})
    (k_0 - m^{*}_{B_c} -\omega^*_D)}
    \right|_{k_{0} = m^{*}_{B_c} - \omega^*_D},
\label{IBsD}
\end{eqnarray}
and $\omega^*_{B^*,D}=(\textbf{k}^{2}+m_{B^*,D}^{*2})^{1/2}$.
The divergence in the self-energy integral is regularized by the product of vertex form factors 
$F_{B_c B^* D} (\textbf{k}^2) = u_{B_cB^*}(\textbf{k}^2)u_{B_c D}(\textbf{k}^2)$ given by
$u_{B_c B^*} = \left( \frac{\Lambda^2_{B^*} + m^{*2}_{B_c}}
{\Lambda^2_{B^*} + 4\omega^{*2}_{B^*} (\textbf{k}^2)} \right)^2$ and
$u_{B_c D} = \left( \frac{\Lambda^2_{D} + m^{*2}_{B_c}}
{\Lambda^2_{D} + 4\omega^{*2}_{D} (\textbf{k}^2)} \right)^2$,
with $\Lambda_{B^*}$ and $\Lambda_{D}$ being the cutoff masses associated with the $B^*$ and $D$
mesons, respectively.
We use the common value $\Lambda = \Lambda_{B^*} = \Lambda_{D}$ in the same range
adopted for the heavy quarkonia case
$\Lambda \equiv \Lambda_B$ = 2000, 3000, 4000, 5000, and 6000 MeV.
Also, for all the other form factors of mesons,
the common cutoff mass will be used, denoted by $\Lambda$.
A similar calculation is performed to obtain the $BD^*$ loop contribution,
namely, in Eqs.~(\ref{SigBsD}) and~(\ref{IBsD}), as well as in the form factors,
by replacing $(B^*,D) \to (B,D^*)$. The free-space self-energy is obtained by
the replacement $m^*_{B_{c},B,B^*,D,D^*} \rightarrow m_{B_{c},B,B^*,D,D^*}$.
The calculations of the $B_s$ and $D_s$ meson self-energies are done likewise.

\begin{figure}[htb]%
\vspace{6ex}
\centering
\hspace*{-2ex}
\includegraphics[width=5.5cm]{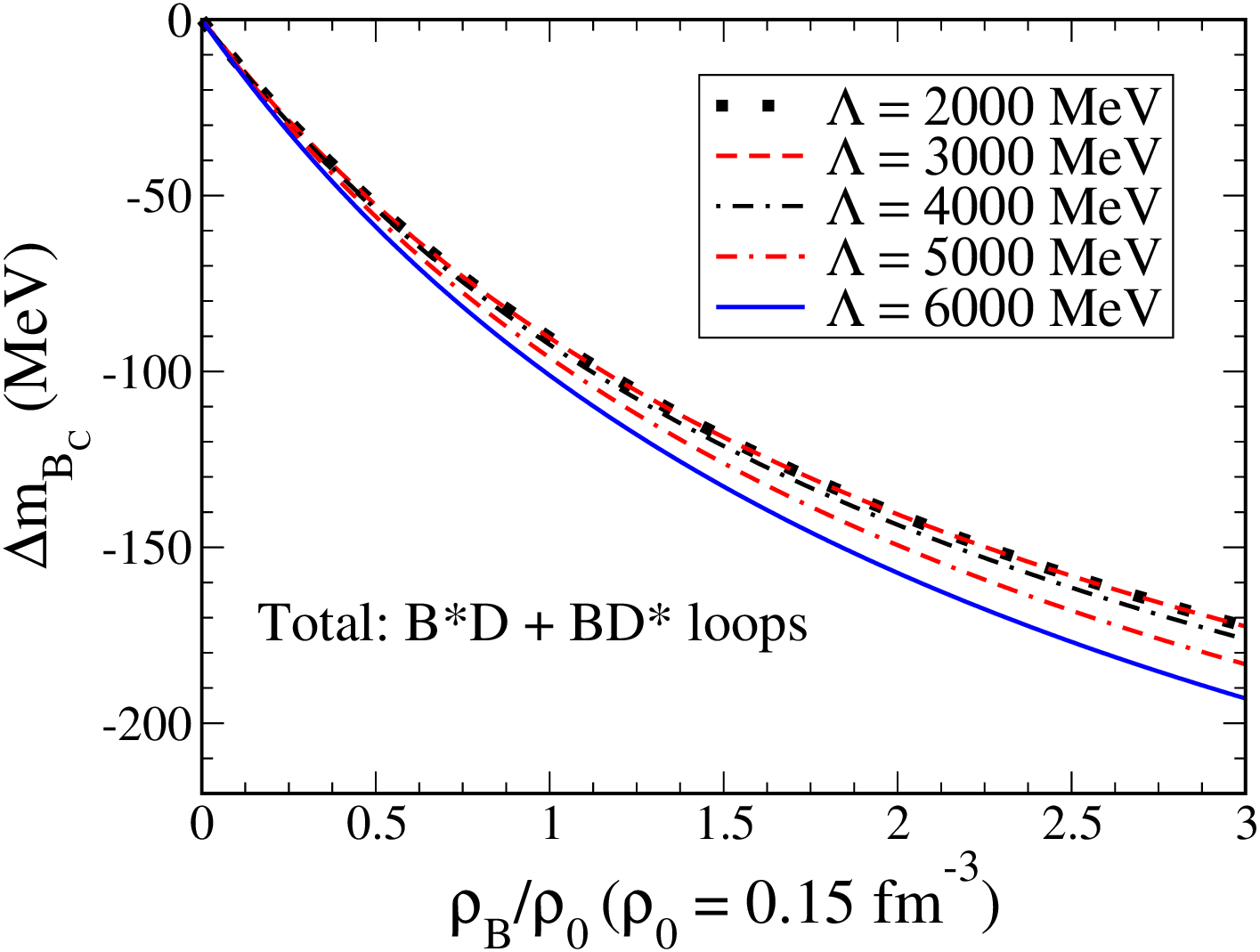}
\hspace{5ex}
\includegraphics[width=5.3cm]{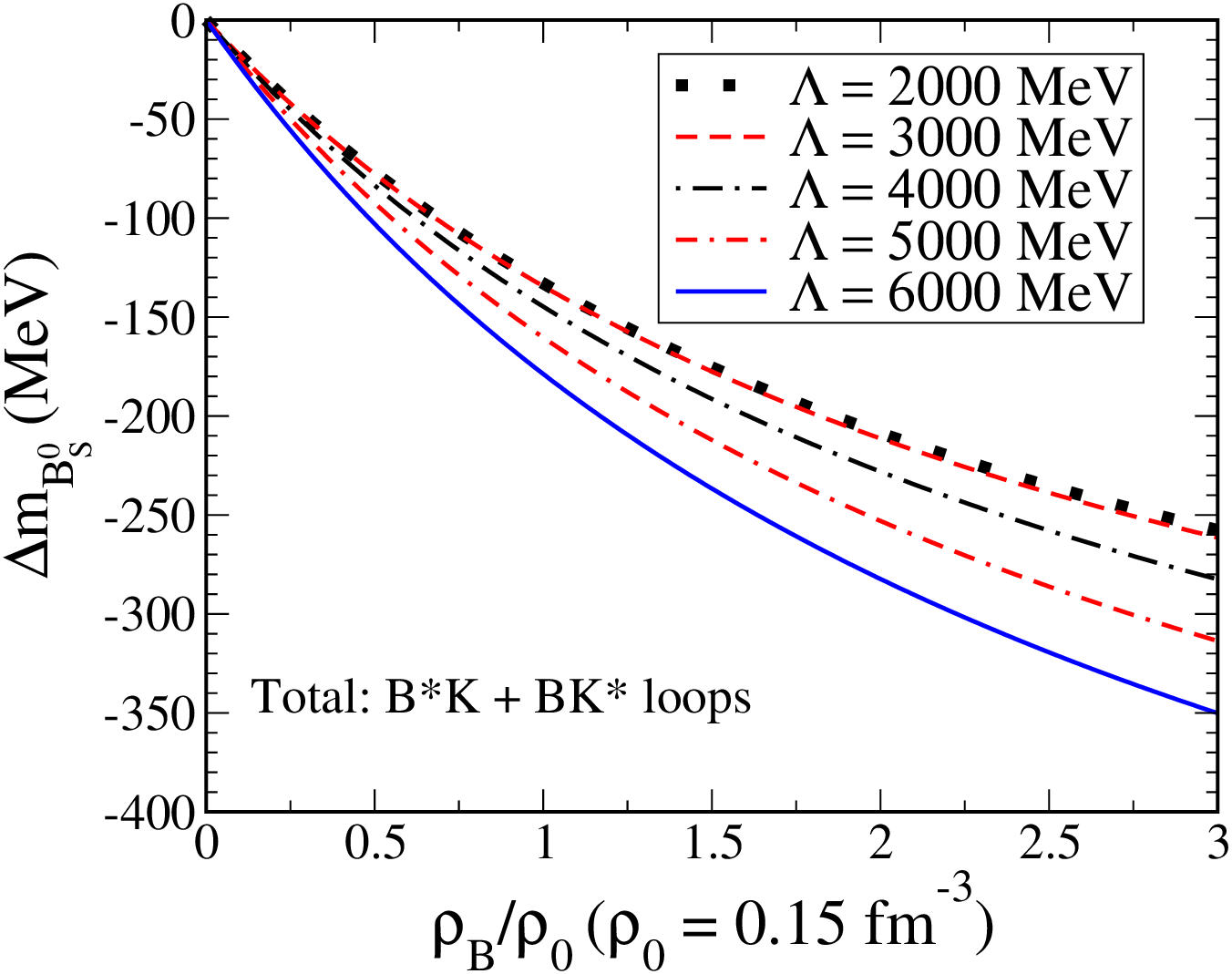}
\hspace{5ex}
\includegraphics[width=5.3cm]{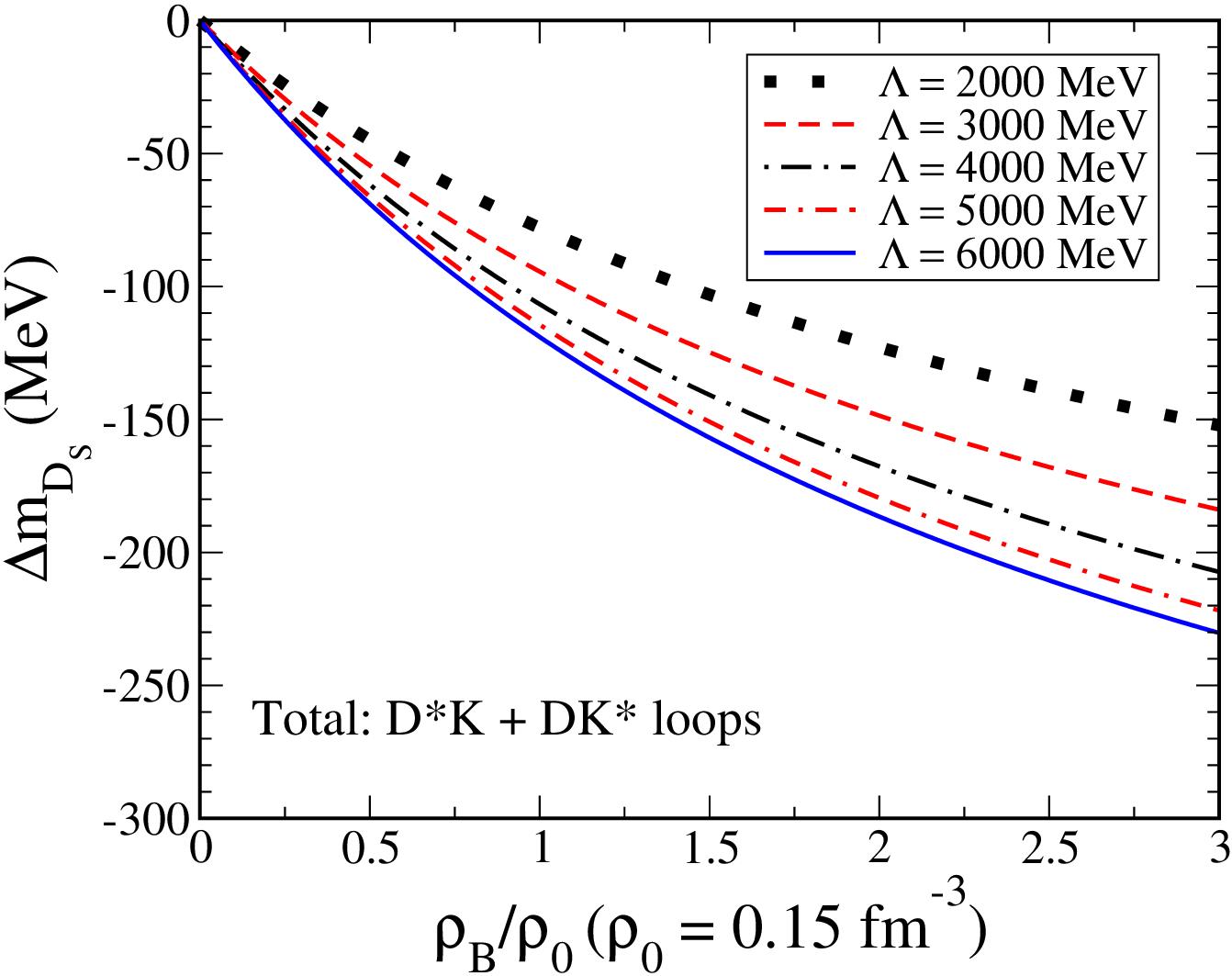}
\caption{In-medium mass shift of $B_c$ (left), $B_s$ (center) and $D_s$ (right)
mesons versus baryon density ($\rho_B/\rho_0$) for five different
values of the cutoff mass $\Lambda$.}
\label{deltam}
\end{figure}

We estimate the nuclear density-dependent mass shifts
of the $B_c$, $B_s$ and $D_s$ mesons solving Eq.~(\ref{phymass}). The results are presented in
Fig~\ref{deltam}
as a function of the nuclear matter density
($\rho_B/\rho_0$) with $\rho_0 = 0.15$ fm$^{-3}$ for the different
values of the cutoff mass $\Lambda$.

\section{\bm $B_c$-, $B_s$- and $D_s$-nuclear bound states}
\label{scbst}

\begin{figure}[htb]%
\vspace{6ex}
\includegraphics[width=5.5cm]{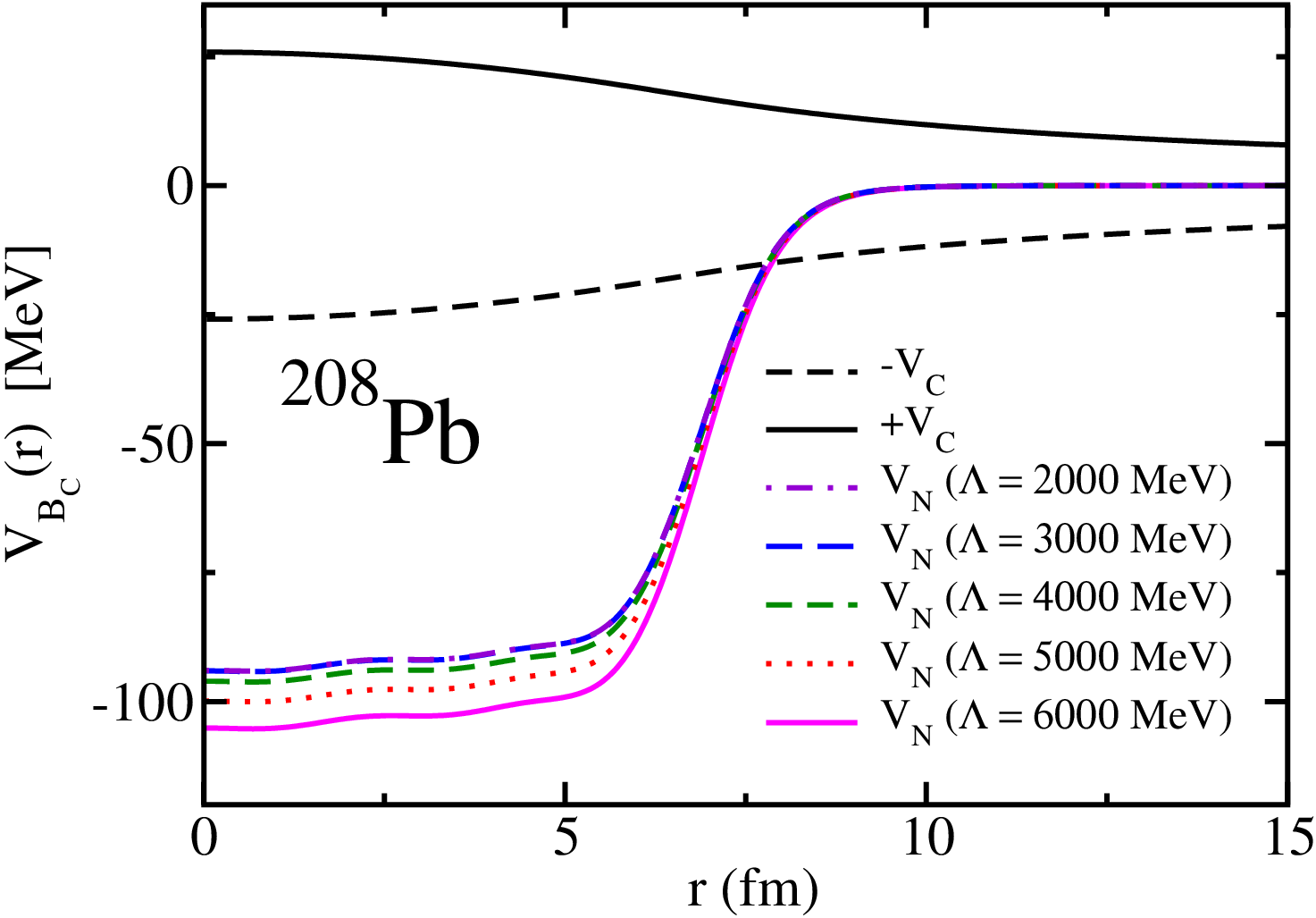}
\hspace{2ex}
\includegraphics[width=5.5cm]{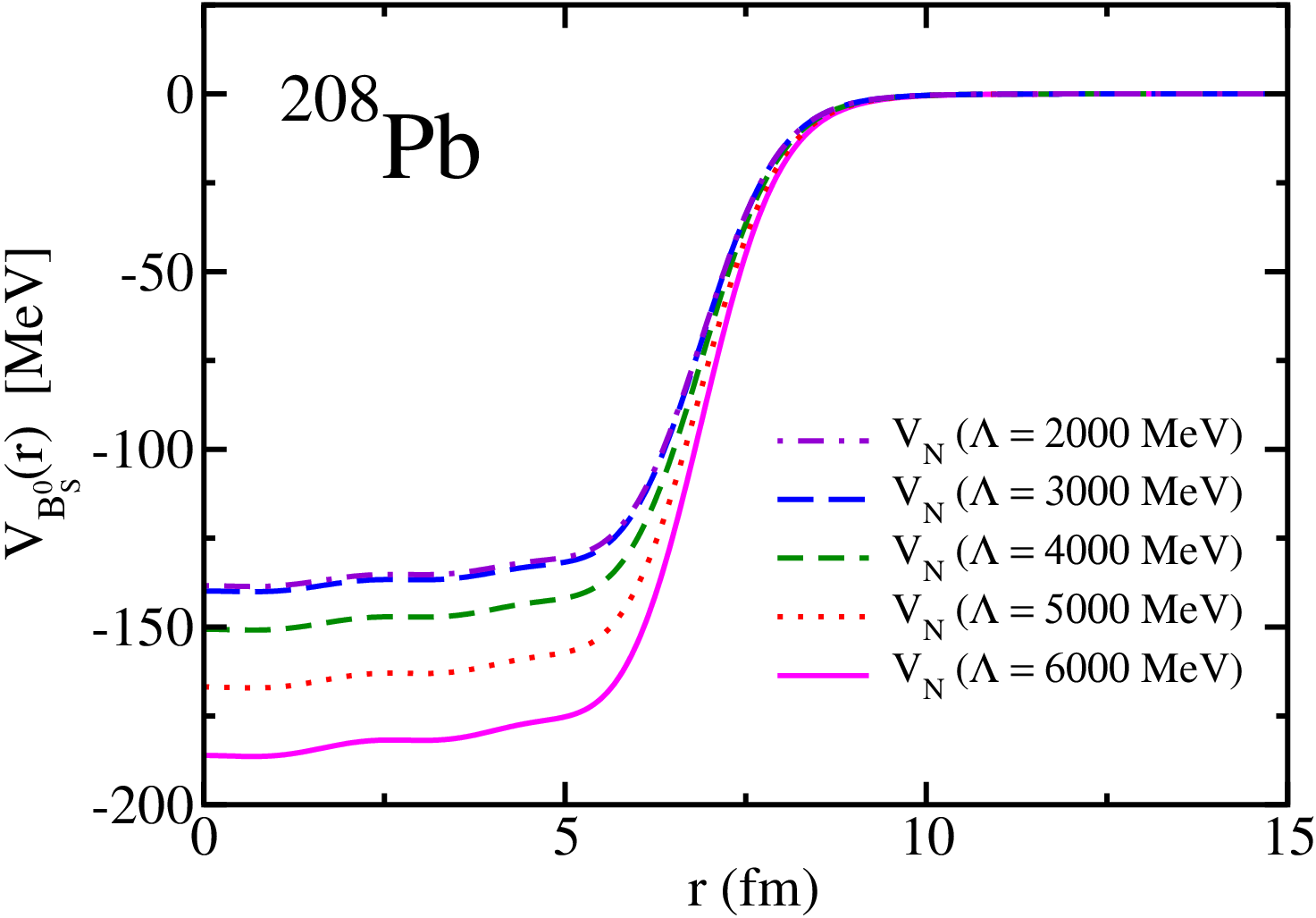}
\hspace{2ex}
\includegraphics[width=5.5cm]{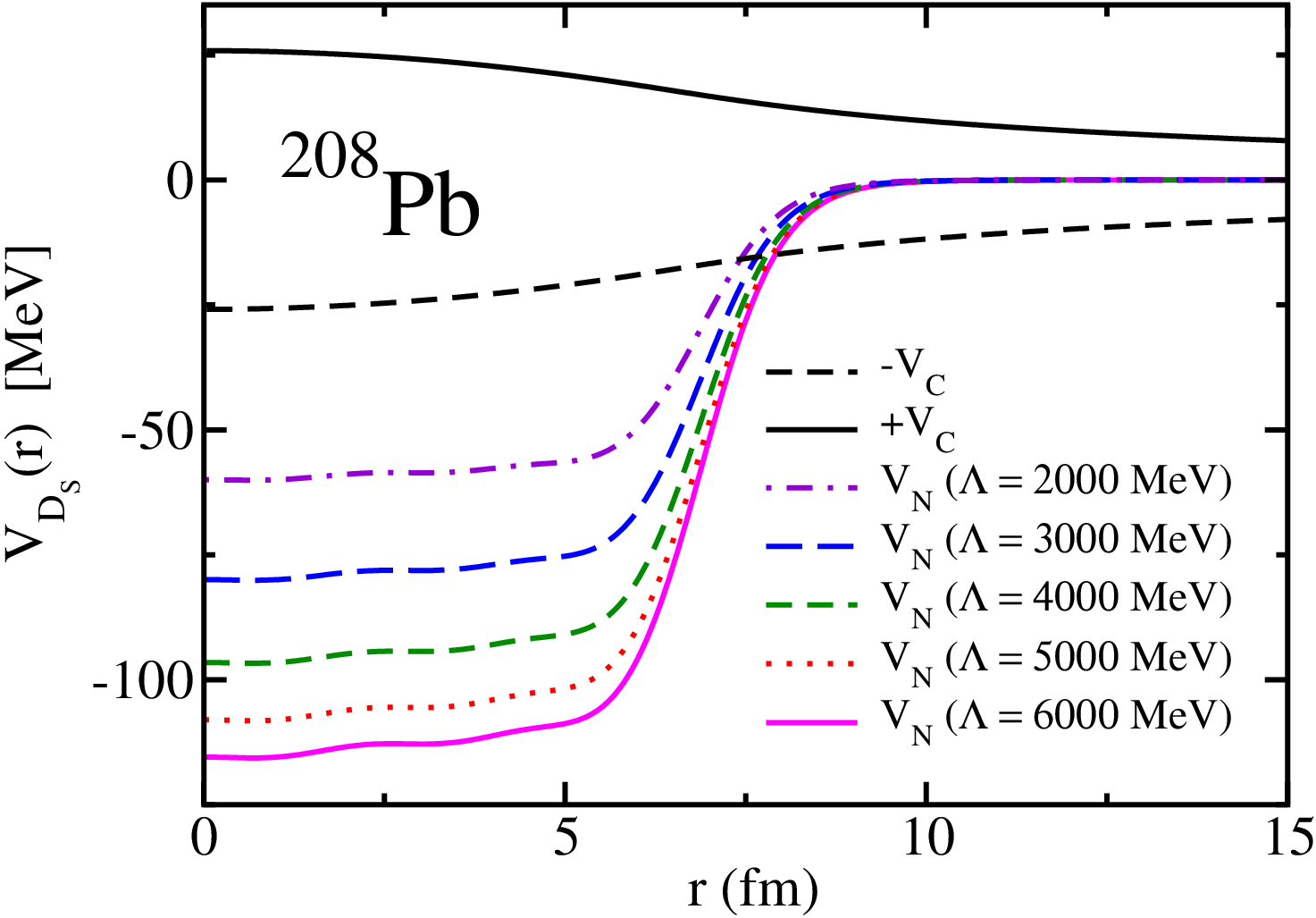}
\caption{Nuclear potentials for the $B_c$-$^{208}$Pb (left), $B_s$-$^{208}$Pb (center) and
$D_s$-$^{208}$Pb (right) for five different values of the cutoff mass $\Lambda$,
together with the attractive and repulsive Coulomb potentials for the $B_c$ and $D_s$ cases.}
\label{nucpot}
\end{figure}

For a meson $h$ and a nucleus of atomic mass $A$
($A$ = $^{4}$He, $^{12}$C, $^{16}$O, $^{40}$Ca, $^{48}$Ca, $^{90}$Zr, $^{208}$Pb),
the coordinate-space nuclear potential is calculated using a local density approximation
\begin{equation}
    V_{h-A} (r=|\vec{r}|)
    = \Delta m_{h} \left( \rho^{A}_{B} (r) \right),
		\label{lda}
\end{equation}
where $r$ is the distance from the center of the nucleus,
$\Delta m_{h}$ is the value of the meson mass shift (Lorentz scalar)
in nuclear matter, and $\rho^{A}_{B} (r)$
is the nuclear density distribution in the nucleus $A$,
which is calculated by the QMC model~\cite{Saito:1996sf} (except in the case of $^4$He nucleus, for
which we use the parameterized nuclear density from Ref.~\cite{Saito:1997ae}).
In Fig.~\ref{nucpot} we presented the nuclear potentials of $B_c$, $B_s$ and $D_s$ inside a
nucleus of $^{208}$Pb for different values of $\Lambda$.
The panels for the $B_c$ and $D_s$ mesons also shown
the Coulomb potentials, which are also  self-consistently obtained within the QMC
model~\cite{Saito:1996sf} when charged mesons are absent (Coulomb mean field).
Since the mean-field
approximation of the QMC model is not good for a light nucleus such as the $^4$He nucleus,
we do not investigate the systems involving the $^4$He nucleus,
when the Coulomb potential is present.
This may be done in the future using a different approach.

We solve the following Klein-Gordon (K.G.) equation in momentum space
\begin{equation}
\left[ \vec{P}^2 + \left( m + V_N \right)^2 \right] \psi = \left( \varepsilon - V_c \right)^2 \psi,
\label{kgecoul}
\end{equation}
where $\vec{P}$ is the relative momentum of the meson and the nucleus, $\psi$ is the momentum-space
wave function of the system, $m$ is the reduced mass of the meson-nucleus system
($m = m_h m_A/(m_h + m_A)$, $m_h$ is the meson mass and $m_A$ the nucleus mass) and $V_N$ is the
Lorentz scalar nuclear potential in momentum space, where
$V_N(r) \equiv V_{h-A} (r)$ (see Eq.~(\ref{lda})), and $V_c$ is the momentum-space Coulomb
potential.

The K.G. equation is solved for each value of the angular momentum
$\ell$ of the meson-nucleus system to calculate the bound-state energies
and to obtain the momentum-space eigen wave function
corresponding to each bound-state energy level of the system.
This requires the decomposition of
the meson-nucleus potential into a given angular momentum $\ell$ waves, which is performed by
applying a double spherical Bessel transform
\begin{equation}
\label{bsstr}
V_{N \ell}(P,P') = \frac{2}{\pi} \int^{\infty}_{0} dr r^{2}
j_{\ell}(Pr) j_{\ell}(P'r) V_{N}(r),
\end{equation}
where $j_\ell$ ($\ell$ = 0, 1, 2, $\cdots$) are the spherical Bessel functions. The Coulomb
potential is decomposed in the same way without any special difficulties.

\section{Results}
\label{scrslt}

\begin{figure}
\includegraphics[width=5.5cm]{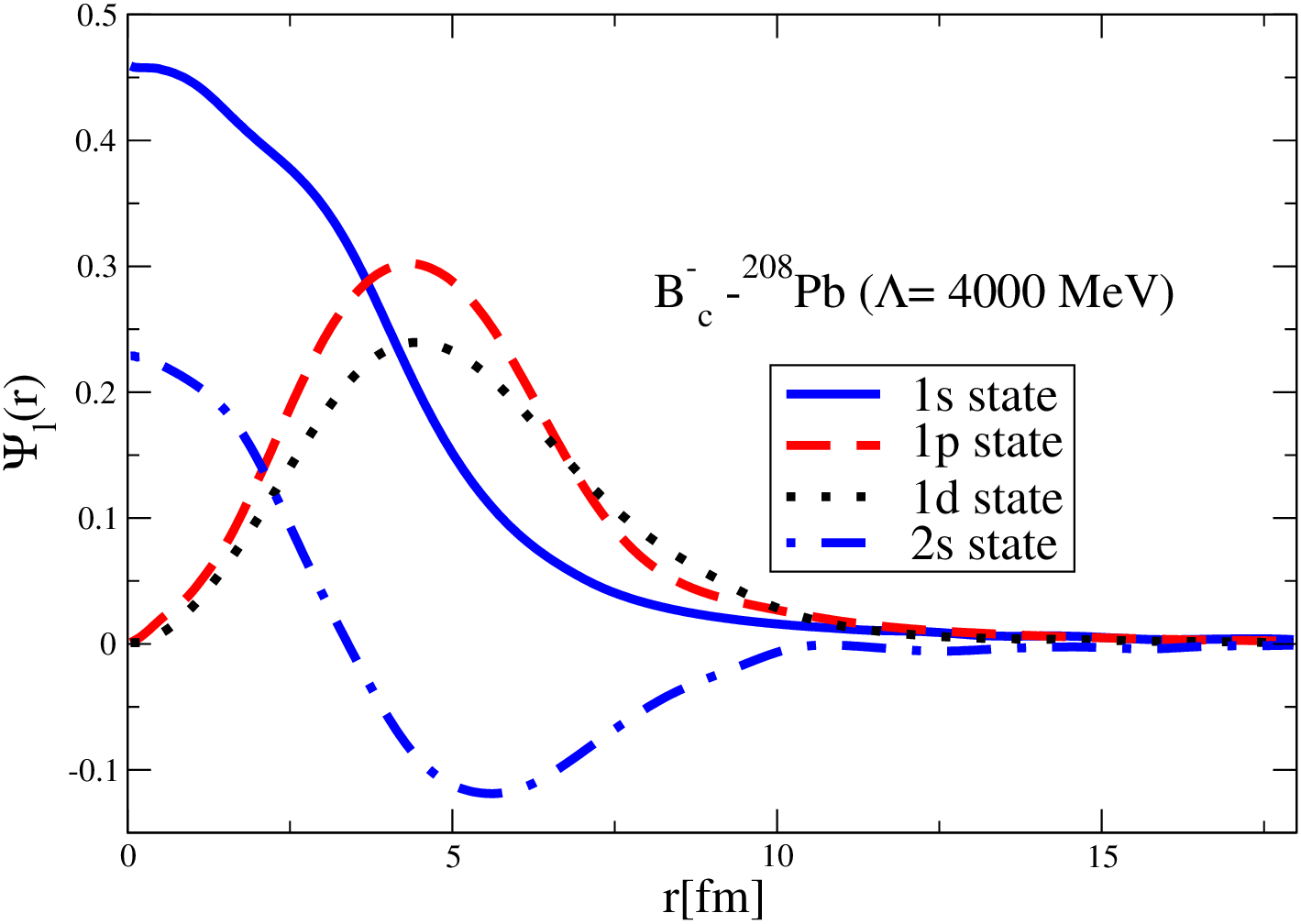}
\hspace{2ex}
\includegraphics[width=5.5cm]{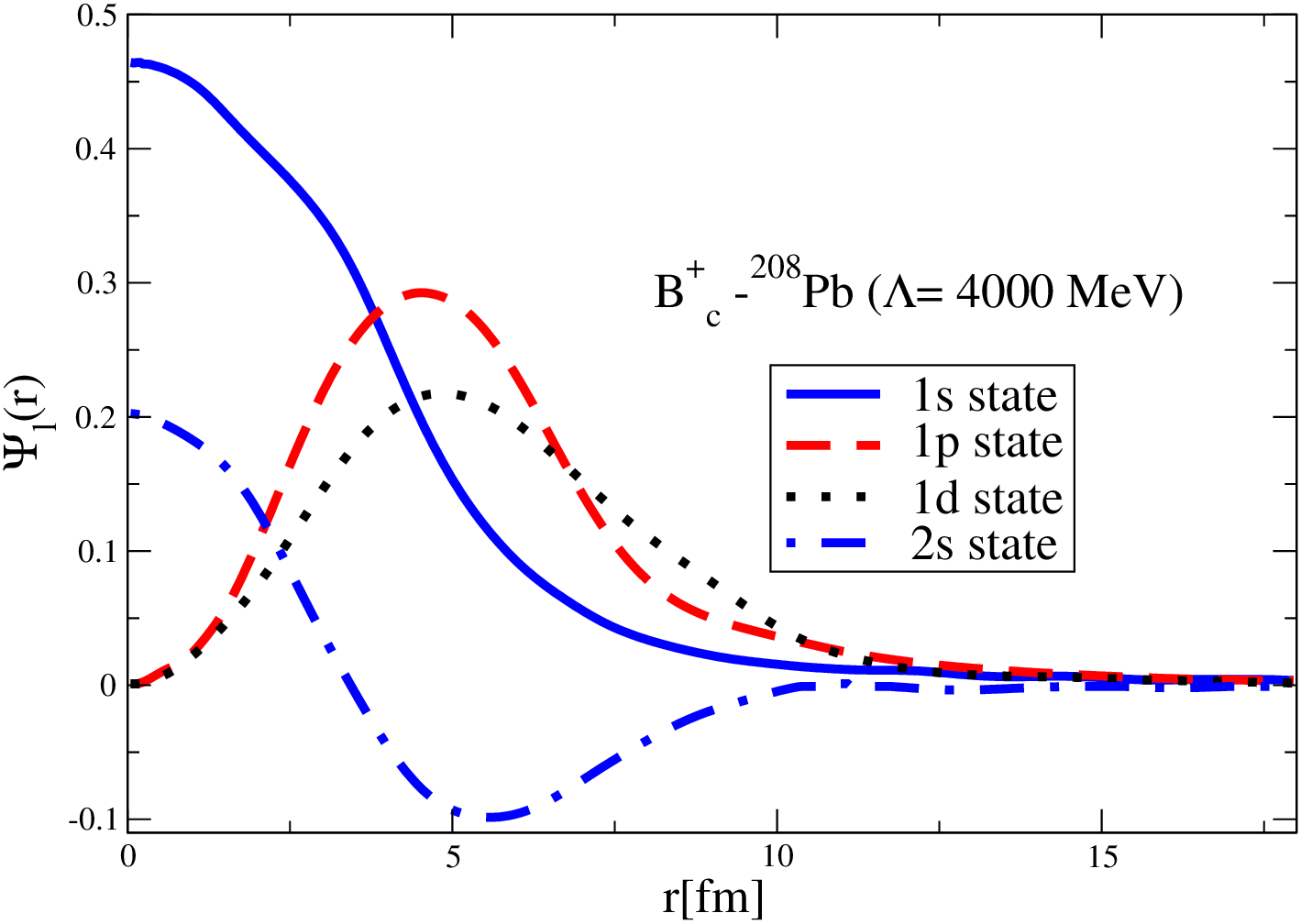}
\\
\vspace{5ex}
\includegraphics[width=5.5cm]{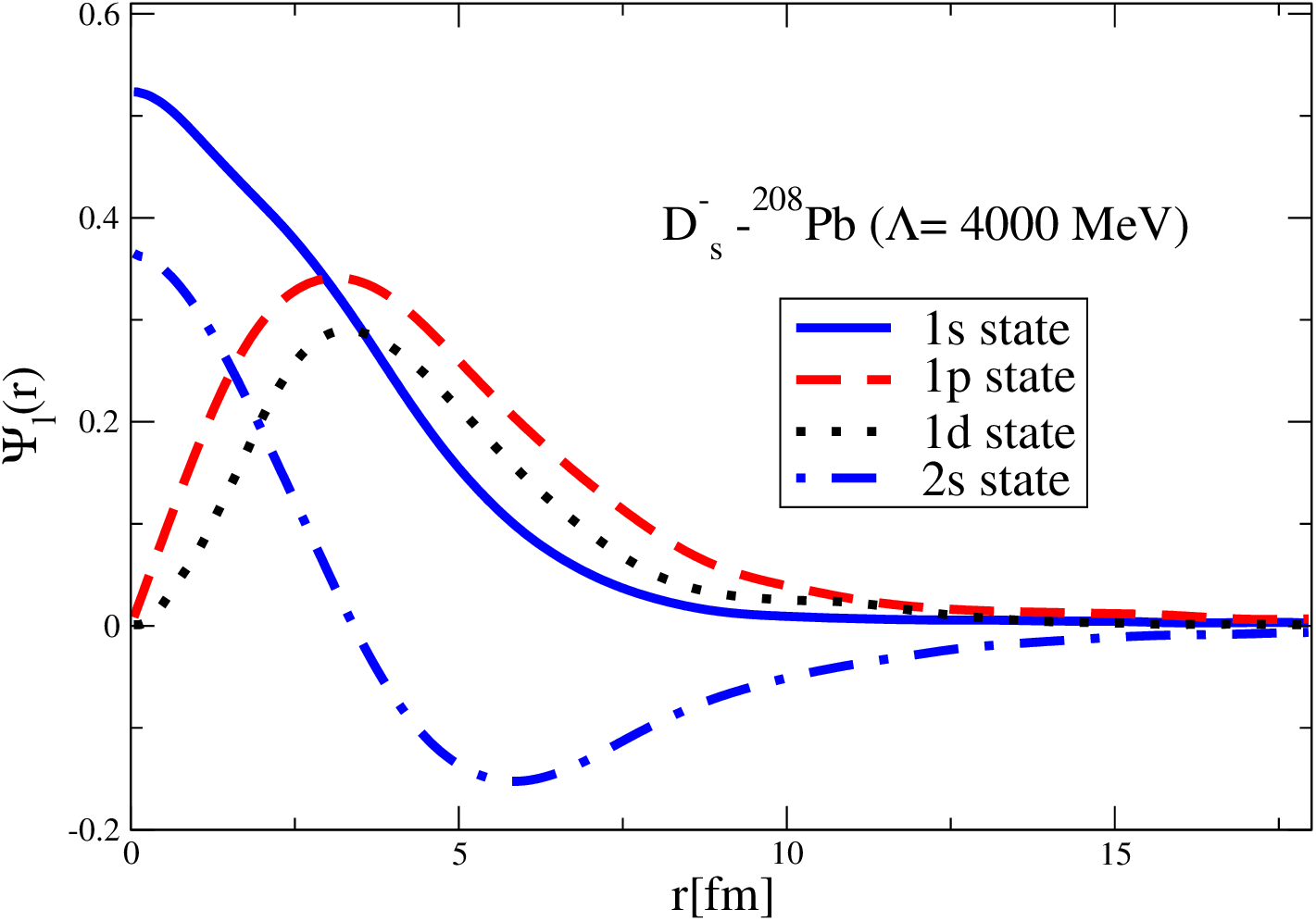}
\hspace{2ex}
\includegraphics[width=5.5cm]{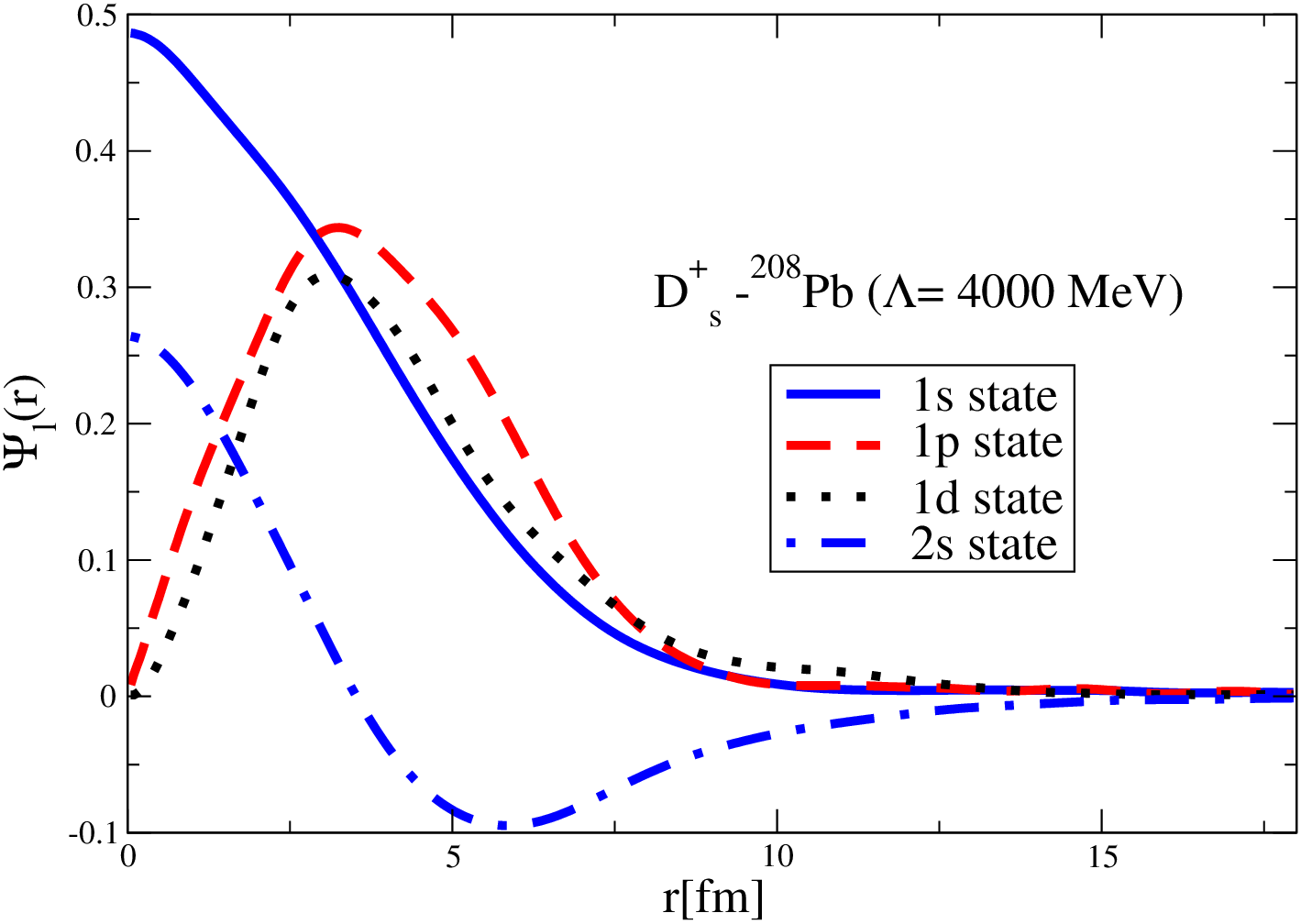}
\caption{Coordinate-space wave functions for the $B^{\pm}_c$-$^{208}$Pb (top) and
$D^{\pm}_s$-$^{208}$Pb (bottom) systems for the central value of the cutoff parameter
$\Lambda_B = 4000$ MeV.}
\label{wfbcds}
\end{figure}

\begin{figure}
\vspace{6ex}
\includegraphics[width=5.5cm]{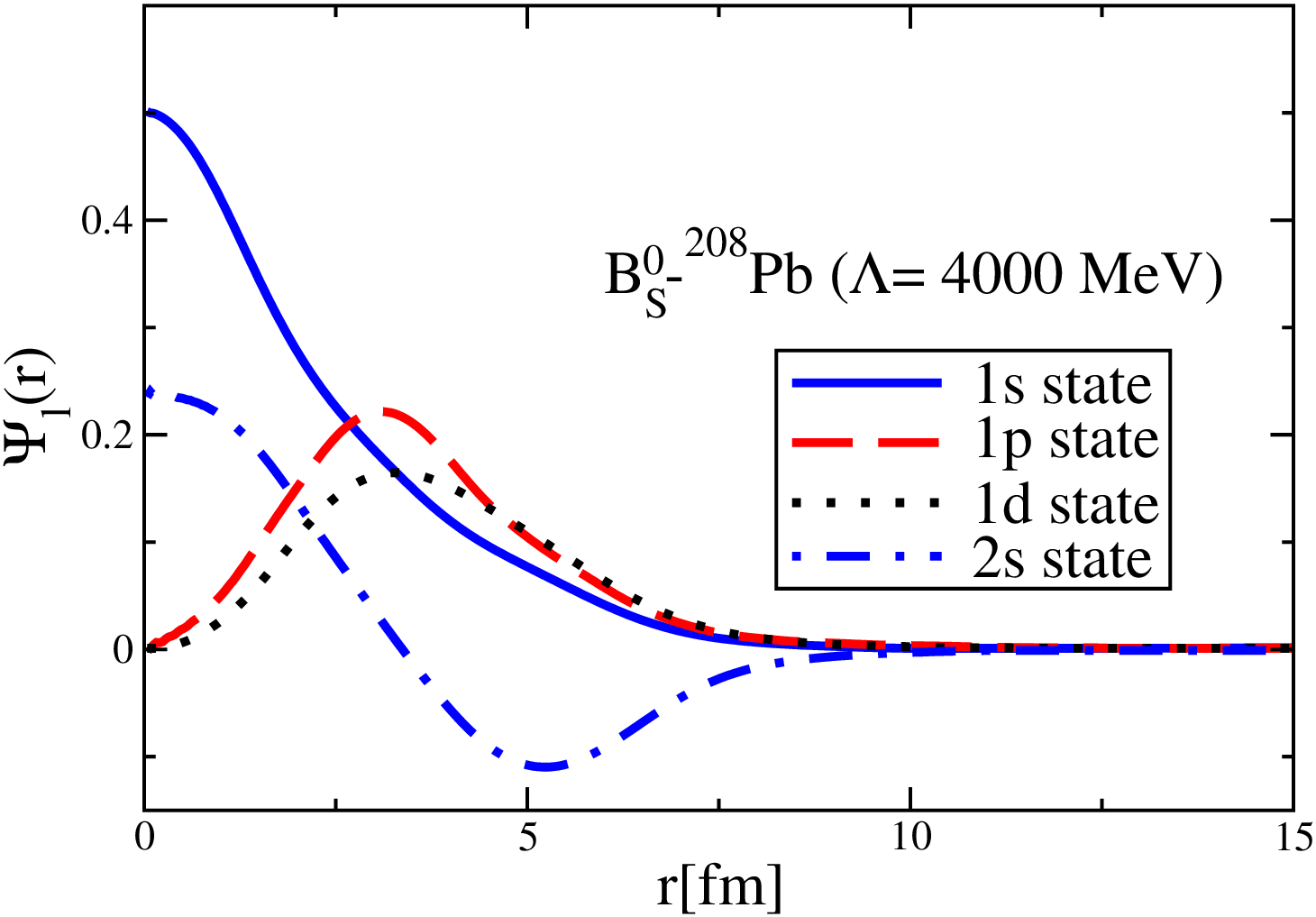}
\caption{Coordinate-space wave functions for the $B^{0}_s$-$^{208}$Pb system for the central value
of the cutoff parameter $\Lambda_B = 4000$ MeV.}
\label{wvfbs}
\end{figure}

The Klein-Gordon equation, Eq.~(\ref{kgecoul}) is numerically solved as described
in~\cite{Heddle:1985dh, Kwon:1978tz,
Zeminiani:2023gqc, Kwan:1978zh, Zeminiani:2024dyo}. We obtain
the bound-state energies of the meson-nucleus systems for each energy level by $E_{n\ell} =
\varepsilon_{n\ell} - m$.
In Tables~\ref{tblbc} to~\ref{tblds} are presented the results for the $B^{\pm}_c$-$^{208}$Pb,
$B^{0}_s$-$^{208}$Pb and $D^{\pm}_s$-$^{208}$Pb systems
for $\Lambda = 2000, 4000,$ and $6000$ MeV.
The more detailed tables of the results are given in
Appendix~\ref{ApxA}. The correspondence of the obtained results with the correct associated energy
levels is confirmed by counting the number of nodes in the corresponding coordinate-space wave
function. The eigenvectors (wave functions) that come out as solutions of Eq.~(\ref{kgecoul}) are
normalized in momentum space and transformed to coordinate space by applying a (single) spherical
Bessel transform to them. The wave functions of the $B^{\pm}_c$-$^{208}$Pb, $B^{0}_s$-$^{208}$Pb and
$D^{\pm}_s$-$^{208}$Pb systems are presented in Figs.~\ref{wfbcds} and~\ref{wvfbs} for
the central value of the common cutoff $\Lambda$ values.

\begin{table}
\caption{\label{tblbc} Bound state energies of $B^{\pm}_c$ in $^{208}$Pb nucleus. 
All dimensioned quantities are in MeV.}
\begin{center}
\begin{tabular}{ll|r|r|r}
  \hline \hline
  & & \multicolumn{3}{c}{Bound state energies (MeV)} \\
\hline
  & & \multicolumn{3}{c}{$B^{-}_c$-$^{208}$Pb} \\
\hline
& $n\ell$ & $\Lambda =2000$ & $\Lambda = 4000$ &
$\Lambda = 6000$ \\
\hline
$^{208}_{B^{-}_c}\text{Pb}$
& 1s & -95.88 & -97.39 & -103.79 \\
& 1p & -70.46 & -71.76 & -77.34 \\
& 1d & -60.31 & -61.61 & -67.23 \\
& 2s & -47.05 & -48.27 & -53.69 \\
\hline
  & & \multicolumn{3}{c}{$B^{+}_c$-$^{208}$Pb} \\
\hline
$^{208}_{B^{+}_c}\text{Pb}$
& 1s & -48.61 & -50.13 & -56.53 \\
& 1p & -29.27 & -30.58 & -36.22 \\
& 1d & -21.37 & -22.48 & -27.45 \\
& 2s & -14.12 & -16.03 & -19.60 \\
\hline
\end{tabular}
\end{center}
\end{table}

\begin{table}
\caption{\label{tblbs} Bound state energies of $B_s$ in $^{208}$Pb nucleus.
All dimensioned quantities are in MeV.}
\begin{center}
\begin{tabular}{ll|r|r|r}
  \hline \hline
  & & \multicolumn{3}{c}{Bound state energies (MeV)} \\
\hline
& $n\ell$ & $\Lambda =2000$ & $\Lambda = 4000$ &
$\Lambda = 6000$ \\
\hline
$^{208}_{B_s}\text{Pb}$
& 1s & -122.08 & -133.47 & -166.62 \\
& 1p & -100.31 & -110.50 & -140.54 \\
& 1d & -90.16 & -100.26 & -129.73 \\
& 2s & -78.81 & -87.87 & -114.13 \\
\hline
\end{tabular}
\end{center}
\end{table}

\begin{table}
\caption{\label{tblds} Bound state energies of $D^{\pm}_s$ in $^{208}$Pb nucleus. 
All dimensioned quantities are in MeV.}
\begin{center}
\begin{tabular}{ll|r|r|r}
  \hline \hline
  & & \multicolumn{3}{c}{Bound state energies (MeV)} \\
\hline
  & & \multicolumn{3}{c}{$D^{-}_s$-$^{208}$Pb} \\
\hline
& $n\ell$ & $\Lambda = 2000$ & $\Lambda = 4000$ &
$\Lambda = 6000$ \\
\hline
$^{208}_{D^{-}_s}\text{Pb}$
& 1s & -57.24 & -88.48 & -104.24 \\
& 1p & -45.52 & -64.91 & -70.40 \\
& 1d & -30.48 & -58.77 & -63.52 \\
& 2s & -16.68 & -27.96 & -32.86 \\
\hline
  & & \multicolumn{3}{c}{$D^{+}_s$-$^{208}$Pb} \\
\hline
$^{208}_{D^{+}_s}\text{Pb}$
& 1s & -24.86 & -58.34 & -82.64 \\
& 1p & -17.65 & -33.27 & -49.64 \\
& 1d & -5.09 & -18.37 & -33.13 \\
& 2s & -1.29 & -13.39 & -16.76 \\
\hline
\end{tabular}
\end{center}
\end{table}

\section{Summary and Conclusion}
\label{sccncl}

The negative shift in the in-medium masses of the two-flavored heavy-heavy mesons
$B_c$, $B_s$ and $D_s$ occurs due to
the enhanced in-medium self-energies of the mesons in atomic nuclei,
where the origin of this is the in-medium negative mass shifts of
the intermediate state excited light-flavored mesons in the heavy-heavy meson
self-energies at the one-loop level.
Such meson-nucleus potentials have been calculated from the mass shifts of
the mesons in nuclear
matter using a local density approximation, neglecting the any effects of the meson widths.
The regularization procedure adopted introduces a cutoff parameter $\Lambda$,
on which the results depend.

By numerically solving the Klein-Gordon equation in momentum space, we have calculated the
single-particle energies and the corresponding coordinate-space wave functions
for each energy level of the meson-nucleus systems for the
$^{4}$He, $^{12}$C, $^{16}$O, $^{40}$Ca, $^{48}$Ca, $^{90}$Zr, and $^{208}$Pb nuclei,
confirming the levels by counting the nodes of the corresponding
coordinate-space wave functions.
The results indicate that the mesons are expected to be bound to all the atomic
nuclei considered in this study. However, the absence of the meson widths may impose difficulties
for the experimental observation of the predicted bound states.

In the future, more realistic studies can be conducted, such as the inclusion of
the meson widths as the imaginary part of the potentials or another regularization
method to properly avoid the divergent behavior of the self-energy loop contributions.


\begin{acknowledgments}

G.N.Z and K.T. were supported by the Instituto Nacional de Ci\^{e}ncia e Tecnologia - Nuclear
Physics and Applications (INCT-FNA), Brazil, Process No. 408419/2024-5.
K.T. was supported by the RCNP Collaboration Research Network Program under
Project No. COREnet 057, and by the National Council for Scientific and Technological
Development - CNPq, Brazil, Processes No. 304199/2022-2 and No. 306866/2026-9,
and by the Sao Paulo Research
Foundation (FAPESP), Process No. 2023/07313-6 and No. 2026/01656-7.

\end{acknowledgments}



\newpage


\appendix
\section[\appendixname~\thesection]{Detailed results}
\label{ApxA}

\begin{table}[htb!]
\caption{\label{Apdx_tblbcminus} Bound state energies of $B^{-}_c$ in
various selected nuclei.
All dimensioned quantities are in MeV.}
\begin{center}
\begin{tabular}{ll|r|r|r}
  \hline \hline
  & & \multicolumn{3}{c}{Bound state energies (MeV)} \\
\hline
& $n\ell$ & $\Lambda =2000$ & $\Lambda = 4000$ &
$\Lambda = 6000$ \\
\hline
$^{12}_{B^{-}_c}\text{C}$
& 1s & -79.12 & -80.63 & -87.03 \\
& 1p & -56.15 & -57.53 & -63.38 \\
& 1d & -25.50 & -25.69 & -26.38 \\
& 2s & -15.04 & -15.82 & -19.25 \\
\hline
$^{16}_{B^{-}_c}\text{O}$
& 1s & -75.00 & -76.16 & -80.94 \\
& 1p & -54.86 & -56.13 & -61.55 \\
& 1d & -23.12 & -24.01 & -27.73 \\
& 2s & -18.11 & -19.03 & -22.85 \\
\hline
$^{40}_{B^{-}_c}\text{Ca}$
& 1s & -104.27 & -105.69 & -111.87 \\
& 1p & -81.71 & -83.51 & -91.34 \\
& 1d & -75.63 & -77.07 & -83.13 \\
& 2s & -39.01 & -40.09 & -44.72 \\
\hline
$^{48}_{B^{-}_c}\text{Ca}$
& 1s & -96.63 & -98.37 & -105.81 \\
& 1p & -72.02 & -73.56 & -80.24 \\
& 1d & -66.56 & -67.85 & -73.32 \\
& 2s & -38.04 & -39.25 & -44.38 \\
\hline
$^{90}_{B^{-}_c}\text{Zr}$
& 1s & -96.34 & -98.32 & -106.82 \\
& 1p & -83.82 & -85.44 & -92.35 \\
& 1d & -76.80 & -78.57 & -86.18 \\
& 2s & -52.43 & -53.27 & -57.20 \\
\hline
$^{208}_{B^{-}_c}\text{Pb}$
& 1s & -95.88 & -97.39 & -103.79 \\
& 1p & -70.46 & -71.76 & -77.34 \\
& 1d & -60.31 & -61.61 & -67.23 \\
& 2s & -47.05 & -48.27 & -53.69 \\
\hline
\end{tabular}
\end{center}
\end{table}

\begin{table}[htb!]
\caption{\label{Apdx_tblbcplus} Bound state energies of $B^{+}_c$ in
various selected nuclei.
All dimensioned quantities are in MeV.}
\begin{center}
\begin{tabular}{ll|r|r|r}
  \hline \hline
  & & \multicolumn{3}{c}{Bound state energies (MeV)} \\
\hline
& $n\ell$ & $\Lambda =2000$ & $\Lambda = 4000$ &
$\Lambda = 6000$ \\
\hline
$^{12}_{B^{+}_c}\text{C}$
& 1s & -71.01 & -72.53 & -78.94 \\
& 1p & -49.11 & -50.49 & -56.32 \\
& 1d & -21.37 & -21.55 & -22.20 \\
& 2s & -11.43 & -12.23 & -15.71 \\
\hline
$^{16}_{B^{+}_c}\text{O}$
& 1s & -64.64 & -65.80 & -70.59 \\
& 1p & -45.94 & -47.22 & -52.64 \\
& 1d & -21.01 & -21.91 & -25.09 \\
& 2s & -17.92 & -18.83 & -22.61 \\
\hline
$^{40}_{B^{+}_c}\text{Ca}$
& 1s & -84.89 & -86.31 & -92.49 \\
& 1p & -62.80 & -64.57 & -72.23 \\
& 1d & -58.95 & -60.40 & -66.53 \\
& 2s & -23.54 & -24.60 & -29.15 \\
\hline
$^{48}_{B^{+}_c}\text{Ca}$
& 1s & -77.09 & -78.83 & -86.26 \\
& 1p & -53.64 & -55.13 & -61.60 \\
& 1d & -51.37 & -52.68 & -58.18 \\
& 2s & -23.11 & -24.29 & -29.33 \\
\hline
$^{90}_{B^{+}_c}\text{Zr}$
& 1s & -65.51 & -67.49 & -75.99 \\
& 1p & -55.11 & -56.75 & -63.75 \\
& 1d & -49.16 & -50.92 & -54.87 \\
& 2s & -27.35 & -28.28 & -32.48 \\
\hline
$^{208}_{B^{+}_c}\text{Pb}$
& 1s & -48.61 & -50.13 & -56.53 \\
& 1p & -29.27 & -30.58 & -36.22 \\
& 1d & -21.37 & -22.48 & -27.45 \\
& 2s & -14.12 & -16.03 & -19.60 \\
\hline
\end{tabular}
\end{center}
\end{table}

\begin{table}[htb!]
\caption{\label{Apdx_tblbs} Bound state energies of $B_s$ in
various selected nuclei.
All dimensioned quantities are in MeV.}
\begin{center}
\begin{tabular}{ll|r|r|r}
  \hline \hline
  & & \multicolumn{3}{c}{Bound state energies (MeV)} \\
\hline
& $n\ell$ & $\Lambda =2000$ & $\Lambda = 4000$ &
$\Lambda = 6000$ \\
\hline
$^{4}_{B_s}\text{He}$
& 1s & -139.31 & -153.09 & -192.81 \\
& 1p & -111.39 & -121.60 & -150.64 \\
& 1d & -87.85 & -97.00 & -123.77 \\
& 2s & -82.82 & -91.38 & -116.34 \\
\hline
$^{12}_{B_s}\text{C}$
& 1s & -102.42 & -110.03 & -131.56 \\
& 1p & -80.02 & -87.85 & -111.58 \\
& 1d & -31.89 & -34.23 & -41.86 \\
& 2s & -29.43 & -31.78 & -38.77 \\
\hline
$^{16}_{B_s}\text{O}$
& 1s & -96.67 & -102.63 & -117.88 \\
& 1p & -74.93 & -82.25 & -103.97 \\
& 1d & -61.26 & -67.19 & -85.07 \\
& 2s & -33.23 & -35.37 & -38.88 \\
\hline
$^{40}_{B_s}\text{Ca}$
& 1s & -88.57 & -96.49 & -118.95 \\
& 1p & -79.59 & -88.26 & -113.66 \\
& 1d & -54.83 & -61.20 & -79.91 \\
& 2s & -50.12 & -56.72 & -76.83 \\
\hline
$^{48}_{B_s}\text{Ca}$
& 1s & -99.47 & -108.47 & -133.64 \\
& 1p & -86.24 & -94.89 & -119.81 \\
& 1d & -69.87 & -78.16 & -102.96 \\
& 2s & -68.55 & -76.90 & -101.16 \\
\hline
$^{90}_{B_s}\text{Zr}$
& 1s & -114.09 & -124.75 & -155.42 \\
& 1p & -74.69 & -82.73 & -104.76 \\
& 1d & -52.99 & -61.59 & -88.47 \\
& 2s & -47.87 & -55.26 & -76.50 \\
\hline
$^{208}_{B_s}\text{Pb}$
& 1s & -122.08 & -133.47 & -166.62 \\
& 1p & -100.31 & -110.50 & -140.54 \\
& 1d & -90.16 & -100.26 & -129.73 \\
& 2s & -78.81 & -87.87 & -114.13 \\
\hline
\end{tabular}
\end{center}
\end{table}

\begin{table}[htb!]
\caption{\label{Apdx_tbldsminus} Bound state energies of $D^{-}_s$ in
various selected nuclei.
All dimensioned quantities are in MeV.}
\begin{center}
\begin{tabular}{ll|r|r|r}
  \hline \hline
  & & \multicolumn{3}{c}{Bound state energies (MeV)} \\
\hline
& $n\ell$ & $\Lambda =2000$ & $\Lambda = 4000$ &
$\Lambda = 6000$ \\
\hline
$^{12}_{D^{-}_s}\text{C}$
& 1s & -44.80 & -65.13 & -73.93 \\
& 1p & -26.87 & -45.65 & -58.87 \\
& 1d & -11.10 & -15.87 & -18.83 \\
& 2s & -8.89 & -12.42 & -16.69 \\
\hline
$^{16}_{D^{-}_s}\text{O}$
& 1s & -48.90 & -65.96 & -72.11 \\
& 1p & -31.37 & -52.24 & -62.44 \\
& 1d & -15.70 & -35.71 & -45.68 \\
& 2s & -12.39 & -20.77 & -24.36 \\
\hline
$^{40}_{D^{-}_s}\text{Ca}$
& 1s & -52.83 & -68.76 & -70.78 \\
& 1p & -31.80 & -52.75 & -63.86 \\
& 1d & -20.92 & -41.57 & -52.70 \\
& 2s & -17.43 & -34.68 & -44.44 \\
\hline
$^{48}_{D^{-}_s}\text{Ca}$
& 1s & -53.54 & -72.00 & -79.25 \\
& 1p & -30.49 & -51.10 & -61.95 \\
& 1d & -21.03 & -39.00 & -48.48 \\
& 2s & -18.61 & -34.83 & -43.01 \\
\hline
$^{90}_{D^{-}_s}\text{Zr}$
& 1s & -41.55 & -70.98 & -85.74 \\
& 1p & -31.29 & -49.74 & -59.63 \\
& 1d & -14.84 & -31.03 & -39.15 \\
& 2s & -9.90 & -15.29 & -22.46 \\
\hline
$^{208}_{D^{-}_s}\text{Pb}$
& 1s & -57.24 & -88.48 & -104.24 \\
& 1p & -45.52 & -64.91 & -70.40 \\
& 1d & -30.48 & -58.77 & -63.52 \\
& 2s & -16.68 & -27.96 & -32.86 \\
\hline
\end{tabular}
\end{center}
\end{table}

\begin{table}[htb!]
\caption{\label{Apdx_tbldsplus} Bound state energies of $D^{+}_s$ in
various selected nuclei.
All dimensioned quantities are in MeV.}
\begin{center}
\begin{tabular}{ll|r|r|r}
  \hline \hline
  & & \multicolumn{3}{c}{Bound state energies (MeV)} \\
\hline
& $n\ell$ & $\Lambda =2000$ & $\Lambda = 4000$ &
$\Lambda = 6000$ \\
\hline
$^{12}_{D^{+}_s}\text{C}$
& 1s & -37.18 & -57.51 & -66.32 \\
& 1p & -20.43 & -39.06 & -49.22 \\
& 1d & -5.56 & -10.45 & -13.41 \\
& 2s & -3.56 & -7.93 & -9.73 \\
\hline
$^{16}_{D^{+}_s}\text{O}$
& 1s & -38.91 & -56.05 & -62.25 \\
& 1p & -22.73 & -43.54 & -53.73 \\
& 1d & -7.48 & -27.23 & -37.14 \\
& 2s & -5.52 & -10.22 & -17.04 \\
\hline
$^{40}_{D^{+}_s}\text{Ca}$
& 1s & -34.56 & -40.51 & -42.54 \\
& 1p & -15.73 & -26.71 & -37.82 \\
& 1d & -11.52 & -20.57 & -29.64 \\
& 2s & -2.64 & -11.53 & -22.16 \\
\hline
$^{48}_{D^{+}_s}\text{Ca}$
& 1s & -34.39 & -52.79 & -60.08 \\
& 1p & -14.79 & -35.59 & -46.50 \\
& 1d & -12.36 & -29.65 & -37.75 \\
& 2s & -6.21 & -20.69 & -26.61 \\
\hline
$^{90}_{D^{+}_s}\text{Zr}$
& 1s & -21.27 & -50.44 & -65.13 \\
& 1p & -15.53 & -32.42 & -39.28 \\
& 1d & -8.86 & -20.81 & -27.16 \\
& 2s & -2.28 & -12.50 & -19.24 \\
\hline
$^{208}_{D^{+}_s}\text{Pb}$
& 1s & -24.86 & -58.34 & -82.64 \\
& 1p & -17.65 & -33.27 & -49.64 \\
& 1d & -5.09 & -18.37 & -33.13 \\
& 2s & -1.29 & -13.39 & -16.76 \\
\hline
\end{tabular}
\end{center}
\end{table}


\begin{thebibliography}{100}
\bibitem{Zeminiani:2024dyo}
G.~N.~Zeminiani, J.~J.~Cobos-Mart{\'\i}nez and K.~Tsushima,
Phys. Rev. C \textbf{111}, 055202 (2025).

\bibitem{Krein:2010vp}
G.~Krein, A.~W.~Thomas and K.~Tsushima,
Phys. Lett. B \textbf{697} (2011), 136.

\bibitem{Tsushima:2011kh}
K.~Tsushima, D.~H.~Lu, G.~Krein and A.~W.~Thomas,
Phys. Rev. C \textbf{83} (2011), 065208.

\bibitem{Ko:1992tp}
C.~M.~Ko, P.~Levai, X.~J.~Qiu and C.~T.~Li,
Phys. Rev. C \textbf{45} (1992), 1400.

\bibitem{Asakawa:1992ht}
M.~Asakawa, C.~M.~Ko, P.~Levai and X.~J.~Qiu,
Phys. Rev. C \textbf{46} (1992) R1159.

\bibitem{Hatsuda:1994pi}
T.~Hatsuda and T.~Kunihiro,
Phys. Rept. \textbf{247}, 221 (1994).

\bibitem{Hayano:2008vn}
R.~S.~Hayano and T.~Hatsuda,
Rev. Mod. Phys. \textbf{82}, 2949 (2010).

\bibitem{piAF:2022gvw}
T.~Nishi \textit{et al.} [piAF Collaboration],
Nature Phys. \textbf{19}, 788 (2023).

\bibitem{Friedman:1984yg}
E.~Friedman and G.~Soff,
J. Phys. G \textbf{11}, L37 (1985).

\bibitem{Yamazaki:1996ch}
Yamazaki, T., Hayano, R.S., Itahashi, K. et al.,
Z. Physik A — Hadrons and Nuclei 355, 219 (1996).

\bibitem{Hayano:1998sy}
R.~S.~Hayano, S.~Hirenzaki and A.~Gillitzer,
Eur. Phys. J. A \textbf{6}, 99 (1999).

\bibitem{Tsushima:1998qw}
K.~Tsushima, D.~H.~Lu, A.~W.~Thomas and K.~Saito,
Phys. Lett. B \textbf{443}, 26 (1998).

\bibitem{Tsushima:1998ru}
K.~Tsushima, D.~H.~Lu, A.~W.~Thomas, K.~Saito and R.~H.~Landau,
Phys. Rev. C \textbf{59}, 2824 (1999).

\bibitem{Haider:1986sa}
Q.~Haider and L.~C.~Liu,
Phys. Lett. B \textbf{172}, 257 (1986).

\bibitem{Metag:2017yuh}
V.~Metag, M.~Nanova and E.~Y.~Paryev,
Prog. Part. Nucl. Phys. \textbf{97} (2017), 199.

\bibitem{Bass:2018xmz}
S.~D.~Bass and P.~Moskal,
Rev. Mod. Phys. \textbf{91}, 015003 (2019).

\bibitem{Khreptak:2023lbh}
A.~Khreptak, M.~Skurzok and P.~Moskal,
Front. in Phys. \textbf{11}, 1186457 (2023).

\bibitem{Cobos-Martinez:2023hbp}
J.~J.~Cobos-Mart\'\i{}nez and K.~Tsushima,
Phys. Rev. C \textbf{109}, 025202 (2024).

\bibitem{Nagahiro:2004qz}
H.~Nagahiro and S.~Hirenzaki,
Phys. Rev. Lett. \textbf{94}, 232503 (2005).

\bibitem{Jido:2011pq}
D.~Jido, H.~Nagahiro and S.~Hirenzaki,
Phys. Rev. C \textbf{85}, 032201(R) (2012).

\bibitem{e-PRiME:2025fer}
R.~Sekiya \textit{et al.} [$\eta$-PRiME and Super-FRS Collaborations],
Phys. Rev. Lett. \textbf{136}, 142501 (2026).

\bibitem{CBELSATAPS:2013waf}
M.~Nanova \textit{et al.} [CBELSA/TAPS Collaboration],
Phys. Lett. B \textbf{727}, 417 (2013).

\bibitem{LEPS2BGOegg:2026xxj}
Y.~Matsumura \textit{et al.} [LEPS2/BGOegg],
Phys. Rev. Lett. \textbf{137}, no.5, 051901 (2026).

\bibitem{Tsushima:1998qp}
K.~Tsushima,
Nucl. Phys. A \textbf{670}, 198-201 (2000).

\bibitem{Cobos-Martinez:2023hbp}
J.~J.~Cobos-Martinez and K.~Tsushima,
Phys. Rev. C \textbf{109}, no.2, 2 (2024).

\bibitem{Chizzali:2022pjd}
E.~Chizzali, Y.~Kamiya, R.~Del Grande, T.~Doi, L.~Fabbietti, T.~Hatsuda and Y.~Lyu,
Phys. Lett. B \textbf{848}  (2024), 138358.

\bibitem{Etminan:2024vkv}
F.~Etminan and A.~Aalimi,
Phys. Rev. C \textbf{109}, 054002 (2024).

\bibitem{Cobos-Martinez:2017vtr}
J.~J.~Cobos-Mart\'\i{}nez, K.~Tsushima, G.~Krein and A.~W.~Thomas,
Phys. Lett. B \textbf{771}, 113 (2017).

\bibitem{Cobos-Martinez:2017woo}
J.~J.~Cobos-Mart\'\i{}nez, K.~Tsushima, G.~Krein and A.~W.~Thomas,
Phys. Rev. C \textbf{96}, 035201 (2017).


\bibitem{Kim:2019ybi}
H.~Kim and P.~Gubler,
Phys. Lett. B \textbf{805}, 135412 (2020).


\bibitem{Arifi:2026eus}
A.~J.~Arifi, P.~Gubler and K.~Tsushima,
Phys. Rev. D \textbf{114}, 034041 (2026).


\bibitem{Tsushima:2002cc}
K.~Tsushima and F.~Khanna,
Phys. Lett. B \textbf{552}, 138 (2003).

\bibitem{Hilger:2008jg}
T.~Hilger, R.~Thomas and B.~K\"ampfer,
Phys. Rev. C \textbf{79}, 025202 (2009).

\bibitem{Tolos:2007vh}
L.~Tolos, A.~Ramos and T.~Mizutani,
Phys. Rev. C \textbf{77}, 015207 (2008).

\bibitem{Suzuki:2015est}
K.~Suzuki, P.~Gubler and M.~Oka,
Phys. Rev. C \textbf{93}, 045209 (2016).

\bibitem{Hosaka:2016ypm}
A.~Hosaka, T.~Hyodo, K.~Sudoh, Y.~Yamaguchi and S.~Yasui,
Prog. Part. Nucl. Phys. \textbf{96} (2017), 88.

\bibitem{Krein:2017usp}
G.~Krein, A.~W.~Thomas and K.~Tsushima,
Prog. Part. Nucl. Phys. \textbf{100} (2018), 161.

\bibitem{Brodsky:1989jd}
S.~J.~Brodsky, I.~A.~Schmidt and G.~F.~de Teramond,
Phys. Rev. Lett. \textbf{64} (1990), 1011.

\bibitem{Lee:2000csl}
S.~H.~Lee and C.~M.~Ko,
Phys. Rev. C \textbf{67} (2003), 038202.

\bibitem{Krein:2013rha}
G.~Krein,
J. Phys. Conf. Ser. \textbf{422} (2013), 012012.

\bibitem{Klingl:1998sr}
F.~Klingl, S.~s.~Kim, S.~H.~Lee, P.~Morath and W.~Weise,
Phys. Rev. Lett. \textbf{82} (1999), 3396; \textbf{83} (1999), 4224.

\bibitem{Hayashigaki:1998ey}
A.~Hayashigaki,
Prog. Theor. Phys. \textbf{101} (1999), 923.

\bibitem{Kumar:2010hs}
A.~Kumar and A.~Mishra,
Phys. Rev. C \textbf{82} (2010), 045207.

\bibitem{Belyaev:2006vn}
V.~B.~Belyaev, N.~V.~Shevchenko, A.~I.~Fix and W.~Sandhas,
Nucl. Phys. A \textbf{780} (2006), 100.

\bibitem{Yokota:2013sfa}
A.~Yokota, E.~Hiyama and M.~Oka,
PTEP \textbf{2013} (2013), 113D01.

\bibitem{Peskin:1979va}
M.~E.~Peskin,
Nucl. Phys. B \textbf{156} (1979), 365.

\bibitem{Kharzeev:1995ij}
D.~Kharzeev,
Proc. Int. Sch. Phys. Fermi \textbf{130} (1996), 105.

\bibitem{Kaidalov:1992hd}
A.~B.~Kaidalov and P.~E.~Volkovitsky,
Phys. Rev. Lett. \textbf{69} (1992), 3155.

\bibitem{Luke:1992tm}
M.~E.~Luke, A.~V.~Manohar and M.~J.~Savage,
Phys. Lett. B \textbf{288} (1992), 355.

\bibitem{deTeramond:1997ny}
G.~F.~de Teramond, R.~Espinoza and M.~Ortega-Rodriguez,
Phys. Rev. D \textbf{58} (1998), 034012.

\bibitem{Brodsky:1997gh}
S.~J.~Brodsky and G.~A.~Miller,
Phys. Lett. B \textbf{412} (1997), 125.

\bibitem{Sibirtsev:2005ex}
A.~Sibirtsev and M.~B.~Voloshin,
Phys. Rev. D \textbf{71} (2005), 076005.

\bibitem{Voloshin:2007dx}
M.~B.~Voloshin,
Prog. Part. Nucl. Phys. \textbf{61} (2008), 455.

\bibitem{TarrusCastella:2018php}
J.~Tarr\'us Castell\`a and G.~Krein,
Phys. Rev. D \textbf{98} (2018), 014029.

\bibitem{Cobos-Martinez:2020ynh}
J.~J.~Cobos-Mart\'\i{}nez, K.~Tsushima, G.~Krein and A.~W.~Thomas,
Phys. Lett. B \textbf{811} (2020), 135882.

\bibitem{Yokokawa:2006td}
K.~Yokokawa, S.~Sasaki, T.~Hatsuda and A.~Hayashigaki,
Phys. Rev. D \textbf{74} (2006), 034504.

\bibitem{Kawanai:2010ev}
T.~Kawanai and S.~Sasaki,
Phys. Rev. D \textbf{82} (2010), 091501.

\bibitem{Skerbis:2018lew}
U.~Skerbis and S.~Prelovsek,
Phys. Rev. D \textbf{99} (2019), 094505.

\bibitem{Zeminiani:2020aho}
G.~N.~Zeminiani, J.~J.~Cobos-Martinez and K.~Tsushima,
Eur. Phys. J. A \textbf{57}, 259 (2021).

\bibitem{Zeminiani:2021vaq}
G.~N.~Zeminiani,
[arXiv:2201.09158 [nucl-th]].

\bibitem{Zeminiani:2021xvw}
G.~Zeminiani, J.~J.~Cobos-Mart\'\i{}nez and K.~Tsushima,
PoS \textbf{PANIC2021} (2022), 208.

\bibitem{Cobos-Martinez:2022fmt}
J.~J.~Cobos-Mart\'\i{}nez, G.~N.~Zeminiani and K.~Tsushima,
Phys. Rev. C \textbf{105}, 025204 (2022).

\bibitem{Zeminiani:2025dpr}
G.~Zeminiani and K.~Tsushima,
PoS \textbf{HADRON2025}, 224 (2026).

\bibitem{Cobos-Martinez:2025iqg}
J.~J.~Cobos-Mart\'\i{}nez, G.~N.~Zeminiani and K.~Tsushima,
Symmetry \textbf{17}, 787 (2025).

\bibitem{CDF:1998ihx}
F.~Abe \textit{et al.} [CDF Collaboration],
Phys. Rev. Lett. \textbf{81}, 2432 (1998).

\bibitem{Schroedter:2000ek}
M.~Schroedter, R.~L.~Thews and J.~Rafelski,
Phys. Rev. C \textbf{62}, 024905 (2000).

\bibitem{Wu:2023djn}
B.~Wu, Z.~Tang, M.~He and R.~Rapp,
Phys. Rev. C \textbf{109}, 014906 (2024).

\bibitem{CMS:2022sxl}
A.~Tumasyan \textit{et al.} [CMS Collaboration],
Phys. Rev. Lett. \textbf{128}, 252301 (2022).

\bibitem{ALICE:2021kfc}
S.~Acharya \textit{et al.} [ALICE Collaboration],
Phys. Lett. B \textbf{827}, 136986 (2022).

\bibitem{CMS:2021mzx}
A.~Tumasyan \textit{et al.} [CMS],
Phys. Lett. B \textbf{829}, 137062 (2022).

\bibitem{Zeminiani:2023gqc}
G.~N.~Zeminiani, S.~L.~P.~G.~Beres and K.~Tsushima,
Phys. Rev. D \textbf{110}, 094045 (2024).

\bibitem{Tsushima:2025zlj}
K.~Tsushima, S.~L.~P.~G.~Beres and G.~Zeminiani,
EPJ Web Conf. \textbf{378}, 08001 (2026).

\bibitem{Guichon:1987jp}
P.~A.~Guichon,
Phys.\ Lett.\ B \textbf{200}, 235 (1988).

\bibitem{Guichon:1995ue}
P.~A.~M.~Guichon, K.~Saito, E.~N.~Rodionov and A.~W.~Thomas,
Nucl. Phys. A \textbf{601}, 349 (1996).

\bibitem{Tsushima:1997df}
K.~Tsushima, K.~Saito, A.~W.~Thomas and S.~V.~Wright,
Phys. Lett. B \textbf{429}, 239 (1998); Phys. Lett. B \textbf{436}, 453(E) (1998).

\bibitem{Saito:1996sf}
K.~Saito, K.~Tsushima and A.~W.~Thomas,
Nucl. Phys. A \textbf{609}, 339 (1996).

\bibitem{Saito:2005rv}
  K.~Saito, K.~Tsushima and A.~W.~Thomas,
  Prog.\ Part.\ Nucl.\ Phys.\  {\bf 58}, 1 (2007).

\bibitem{Tsushima:2019wmq}
K.~Tsushima,
AAPPS \textbf{29}, 37 (2019).

\bibitem{Kwan:1978zh}
Y.~R.~Kwan and F.~Tabakin,
Phys. Rev. C \textbf{18}, 932 (1978).

\bibitem{Kwon:1978tz}
Y.~R.~Kwon, Hadronic atoms in momentum space, Ph.D.
thesis, University of Pittsburgh, 1978.

\bibitem{Heddle:1985dh}
D.~P.~Heddle, Y.~R.~Kwon and F.~Tabakin,
Comput. Phys. Commun. \textbf{38}, 71 (1985).

\bibitem{Saito:1997ae}
K.~Saito, K.~Tsushima and A.~W.~Thomas,
Phys. Rev. C \textbf{56}, 566 (1997).
\end{thebibliography}
\end{document}